\documentclass[11pt, english]{article}
\usepackage{enumerate}
\usepackage{graphicx}
\usepackage{caption}
\usepackage{float}
\usepackage{placeins}
\usepackage{pdflscape}
\usepackage{amsmath, mleftright}
\usepackage{enumitem}

\DeclareMathOperator*{\dom}{dom}

\usepackage{xparse}
\usepackage{mathtools, nccmath}

\usepackage[ruled, linesnumbered]{algorithm2e}
\SetAlFnt{\small}
\SetAlCapFnt{\small}
\SetAlCapNameFnt{\small}
\SetAlgoNlRelativeSize{-1}
\SetAlgoSkip{smallskip}
\usepackage[T1]{fontenc}
\usepackage[utf8]{inputenc}
\usepackage[a4paper]{geometry}
\usepackage{amsthm, amsfonts, amssymb}
\usepackage[bb=dsserif]{mathalpha} 
\usepackage{setspace}
\usepackage{etoolbox}
\AtBeginEnvironment{algorithm}{\singlespacing}
\usepackage{hyperref}
\usepackage[dvipsnames]{xcolor}
\usepackage{tikz}
\usetikzlibrary{arrows.meta, positioning, calc}
\definecolor{airforceblue}{rgb}{0.36, 0.54, 0.66}
\hypersetup{linkcolor=airforceblue,citecolor=airforceblue,urlcolor=black,
filecolor=red,colorlinks=true}

\makeatletter
\def\@fnsymbol#1{\ensuremath{\ifcase#1\or \dagger\or \ddagger\or
   \mathsection\or \mathparagraph\or \|\or **\or \dagger\dagger
   \or \ddagger\ddagger \else\@ctrerr\fi}}
\makeatother

\usepackage[nameinlink]{cleveref}
\Crefformat{equation}{#2Eq.~(#1)#3}

\makeatletter
\newcommand*{\Fref@abbrev}{%
  \Crefformat{figure}{##2Fig.~##1##3}%
  \Crefmultiformat{figure}{Figs.~##2##1##3}{ and ##2##1##3}%
                          {, ##2##1##3}{ and ##2##1##3}%
  \Crefrangeformat{figure}{Figs.~##3##1##4 to ##5##2##6}%
}
\newcommand*{\Fref@restore}{%
  \Crefformat{figure}{##2Figure~##1##3}%
  \Crefmultiformat{figure}{Figures~##2##1##3}{ and ##2##1##3}%
                          {, ##2##1##3}{ and ##2##1##3}%
  \Crefrangeformat{figure}{Figures~##3##1##4 to ##5##2##6}%
}
\newcommand*{\Fref}[1]{\Fref@abbrev\Cref{#1}\Fref@restore}
\makeatother

\makeatletter
\renewcommand*{\eqref}[1]{%
  \hyperref[{#1}]{\textup{\tagform@{\ref*{#1}}}}%
}
\makeatother

\usepackage{booktabs}
\usepackage[normalem]{ulem}
\useunder{\uline}{\ul}{}

\usepackage{makecell}

\usepackage[round,nonamebreak]{natbib}
\usepackage{babel}

\usepackage{enumitem}

\usepackage{datetime} 
\newdateformat{monthyeardate}{%
  \monthname[\THEMONTH], \THEYEAR}

\theoremstyle{plain}
\newtheorem{proposition}{Proposition}
\newtheorem{theorem}{Theorem}
\newtheorem{corollary}{Corollary}[theorem]
\newtheorem{lemma}{Lemma}

\theoremstyle{definition}
\newtheorem{example}{Example}
\newtheorem{definition}{Definition}
\newtheorem{assumption}{Assumption}
\newtheorem*{remark}{Remark}

\newcommand{\R}{\mathbb{R}}

\newcommand\fnote[1]{\captionsetup{justification=raggedright, singlelinecheck=false,
font=footnotesize}\caption*{#1}}

\newenvironment{tight_enumerate}{
\begin{enumerate}[(i)]
  \setlength{\itemsep}{0pt}
  \setlength{\parskip}{0pt}
}{\end{enumerate}}

\NewDocumentCommand{\evalat}{sO{\big}mm}{%
  \IfBooleanTF{#1}
   {\mleft. #3 \mright|_{#4}}
   {#3#2|_{#4}}%
}

\newcommand{\ve}{\varepsilon}
\newcommand{\vs}{s}

\newif\ifreview
\reviewtrue
\ifreview
  
  \newcommand{\rdel}[1]{{\color{red}\sout{#1}}}
  \newcommand{\rnote}[1]{{\color{OliveGreen}\textsf{\small[Review: #1]}}}
\else
  
  \newcommand{\rdel}[1]{}
  \newcommand{\rnote}[1]{}
\fi

\begin{document}

\title{Policy-Tree Descendant Algorithm for Solving Consumption--%
Saving Problems with a Safety Net\thanks{
The authors thank the participants of Econometric Society Dynamic
Structural Econometrics summer schools and conferences,
Petr Sedl\'{a}\v{c}ek, Juergen Meinecke,
and John Stachurski
for helpful comments and discussion.
Iskhakov acknowledges financial support
from the Australian Research Council (FT180100632 and DP250104551).
The code for the PTD algorithm is available at \url{https://github.com/fediskhakov/ptd_paper}.
}}

\date{\monthyeardate\today}

\author{Wending Liu\thanks{Australian National University
    \href{mailto:Wending.Liu@anu.edu.au}{\texttt{Wending.Liu@anu.edu.au}}}
  ~and Fedor Iskhakov\thanks{Stony Brook University and Deakin University
    \href{mailto:fedor.iskhakov@stonybrook.edu}{\texttt{fedor.iskhakov@stonybrook.edu}}}}
\maketitle

\noindent \begin{center}
  \par\end{center}

\begin{abstract}

  This paper develops a new algorithm for solving life-cycle
  consumption--saving problems that feature social insurance in the
  form of an exogenous consumption floor.  Despite the proliferation
  of this setup in the literature, the fact that such safety-net
  programs render the dynamic optimization problem non-convex and the
  optimal consumption policy discontinuous is generally overlooked.
  Applicable to a class of piecewise-affine consumption--saving models, the policy-tree descendant (PTD) algorithm developed in this paper
  accurately tracks the discontinuity points of the policy function
  and computes it using a graph-theoretic representation without the
  need to discretize the state space.
  In a series of simulation exercises, we compare the performance of
  the PTD algorithm to the existing endogenous grid methods for
  non-convex dynamic optimization problems.
  Being grid-free, PTD pays its computational cost per simulated path
  rather than per parameter configuration.
  Apart from the cost of numerical integration, PTD's computational cost
  does not grow with the dimension of the exogenous state space.
  In our experiments the accuracy of the PTD solver matches the
  endogenous grid benchmarks, while in the empirically relevant regime of
  heterogeneous agents---few simulated paths per parameter
  configuration---the PTD methods can be more than two orders of
  magnitude faster.

  \bigskip{}

  \smallskip{}
  \bigskip{}

\end{abstract}


\begin{spacing}{1.5} 

  \section{Introduction}
  \label{sec: intro}

The life-cycle model of intertemporal consumption--saving decisions is a workhorse
in macroeconomics, labor, and public economics, and many of its applications
extend it with a social insurance program.
The simplest such extension is a consumption floor,\footnote{We use ``consumption floor'', ``safety net'', and ``social insurance'' interchangeably in this paper.}
under which the government makes a means-tested transfer whenever the agent's
wealth would otherwise fall below a predefined level, as in \citet{hubbard1995precautionary, scholz2006americans,de2009life,de2010elderly,li2016housing,fan2024estimation,capatina2026health}.
Next-period cash on hand is then the maximum of
pre-transfer resources---the gross return on saving plus income---and the government-guaranteed floor.
Simple as it is, this safety net changes the nature of the dynamic choice problem.
A poor agent faces two competing local optima: cut consumption and save out of the
transfer region, or consume everything and rely on the floor next period.
The problem becomes non-convex with multiple stationary points, and the first-order
conditions are no longer sufficient to characterize the optimal policy.

A common numerical approach to non-convex dynamic problems is grid search over a finitely discretized consumption choice, embedded in value function iteration or backward induction.\footnote{\citet{skiba1978optimal} and \citet{dechert1983complete} provide early analytical characterizations of non-convex optimal growth problems.} The price is an inevitable loss of accuracy from discretizing a continuous choice. The endogenous grid method (EGM) of \citet{carroll2006method}, based on inverting the Euler equation, delivers both accuracy and speed, but does not apply directly to non-convex problems. \citet{fella2014} adapted EGM to a model with switching costs, and \citet{iskhakov2017endogenous} developed the DC-EGM generalization for simultaneous continuous--discrete choices. In both setups the optimal consumption function is discontinuous at the points where the agent is indifferent between regimes, and the value function---continuous and increasing---exhibits ``upward kinks'' there \citep{clausen2020reverse}, inherited through the link between its derivative and the consumption policy. With a safety net, these kinks and discontinuities arise from switching between relying and not relying on the consumption floor next period---another manifestation of the same non-convexity.

DC-EGM, developed by \citet{iskhakov2017endogenous}, and its multidimensional extension by \citet{druedahl2017general} use the Euler equation to recover state--choice pairs satisfying the first-order conditions, as in the original EGM. In non-convex problems, however, this yields a \emph{correspondence} rather than a function, in both policy and value space. An additional upper-envelope step is then required to recover the value function by locating the intersections of the overlapping branches of the value correspondence. These intersections are exactly the kinks of the value function and the discontinuities of the policy function. \citet{iskhakov2017endogenous} and \citet{druedahl2017general} operationalize this step differently, and \citet{dobrescu2022fast} offer further improvements, but in every case the kink locations are only approximated, and whether all of them are found at all depends on implementation details.

This paper addresses an important source of inaccuracy
in DC-EGM-style solvers:
we locate the kinks in the value function and the discontinuities in the policy function by root finding. We focus on the deterministic setup, which is the hardest in this respect, because kinks and discontinuities multiply and accumulate over backward induction \citep{iskhakov2017endogenous}.
We develop a new \emph{policy-tree descendant} (PTD) algorithm
based on an observation that
the continuous segments of the policy function have
a recursive structure across time periods.
The
natural domain of this observation is
the class of discrete-time models whose optimal policies
are piecewise affine.
Under mild regularity conditions,
this class includes models with HARA preferences paired with a nonnegative-saving constraint and transitions
that are continuous and piecewise affine in savings, such as consumption floors,
piecewise-linear taxes, and tapered transfers.\footnote{Under uncertainty affine consumption policies only
    arise in special cases,
    including quadratic certainty equivalence,
    CARA utility with purely additive income risk and
    nonstochastic returns, and CRRA utility
    with purely multiplicative return risk
    and no labor-income risk \citep{carroll_concavity_1996}.}
For this class we prove that the optimal policy consists of
finitely many affine segments and that PTD computes every segment
in closed form and every
kink location to root-finding precision---avoiding discretization
entirely, with the consumption
floor model as the running illustration.

In essence, the PTD algorithm is a backward induction procedure that represents the optimal policy function as a collection of continuous affine sections we call \emph{policy segments}, and keeps track of the points of discontinuity that separate these segments.
Further, we show that, viewed from the terminal period $T$, the optimal policy can
be represented by a tree graph: each interior policy segment in period $t$ descends from a
parent segment in period $t+1$, while corner segments enter as additional candidates.
The PTD algorithm traverses the policy tree from the terminal period (root) to the initial period (leaves) and builds the policy segments of each period $t$ from the segments of period $t+1$. The coefficients of the affine policy segments are computed in closed form through the inverse Euler equation, similarly to EGM.
Locating the kinks requires root finding,
whose tolerance controls
the numerical precision of the switching points
on the covered domain. Because the procedure is grid-free,
solving these one-dimensional equations
leaves PTD competitive in speed with existing DC-EGM implementations,
whose accuracy is in turn tied to the number
of (endogenous) grid points used to approximate the policy function.

We extend PTD to stochastic models in two ways.
Following \citet{cai2023sceq}, the first builds a certainty-equivalent version of PTD that approximates the stochastic problem with a deterministic one and re-solves the agent's problem at every simulated period, allowing for stochastic transitions; we call this solver PTD-SCEQ. The approximation is coarse, but computationally very cheap.
The second, based on
the one-step rollout of \citet{bertsekas2025course},
allows stochastic transitions one period ahead
and treats the remaining future as deterministic;
we call it PTD-OSA.
It permits a behavioral response to next-period risk and
is intended to improve accuracy, at a higher computational cost.

Numerical exercises across several specifications
of the consumption--saving model with
a safety net show that in deterministic problems PTD
is more accurate than DC-EGM at comparable speed,
and much faster than the DC-EGM configurations that
come closest to its accuracy. In the stochastic models,
most contests have no resolved winner against both alternatives.
In the model with a three-dimensional state space
\citep{hubbard1995precautionary}, both PTD methods yield welfare gains
over G2EGM at some initial cash levels.
The PTD solvers pay their cost per simulated path rather than per calibration:
with few paths per parameter configuration---the relevant regime in
heterogeneous-agent applications---they can be more than two orders of
magnitude faster. Apart from the cost of numerical integration, their cost
does not grow with the dimension of the exogenous state space.

The rest of the paper is organized as follows.
In \Cref{sec: model} we describe the
life-cycle model with consumption floor
that serves as the illustration model throughout the paper.
In \Cref{sec: deterministic solver}
we characterize the class of models with piecewise-affine policies,
develop the PTD solver for its
deterministic members,
and examine its numerical performance against
the DC-EGM algorithm of \citet{iskhakov2017endogenous}.
\Cref{sec: stochastic ptd}
extends the PTD solver to stochastic models.
\Cref{sec: conclusion} provides discussion and concludes.

  \section{Life-Cycle Model with Consumption Floor}
  \label{sec: model}

In this section we lay out the non-convex dynamic consumption--saving problem in the presence of a government-guaranteed consumption floor.
Time is discrete and the agent has a finite horizon of $T$ periods.
At the beginning of time period $t\in\{1,\ldots,T\}$ the agent has
cash on hand $X_t\geqslant0$ and observes an exogenous Markov state
$S_t\in\R^k$.
Subject to the credit constraint, she chooses consumption $C_t\in[0,X_t]$ and holds nonnegative
end-of-period assets $A_t=X_t-C_t \geqslant 0$.
The per-period utility of consumption is given by the CRRA utility function
\begin{equation}
    \label{eq: crra utility}
    u(c)= \frac{c^{1-\gamma}-1}{1-\gamma}, \; \gamma>0, \gamma\neq1;
    \quad
    u(c)= \log(c), \; \gamma= 1,
\end{equation}
where $\gamma$ is the coefficient of relative risk aversion.
We use the extended-real limit at zero, so $u(0)=-\infty$ when $\gamma\geqslant1$.

Let $Y_{t+1}$ be the net income received at the beginning of period $t+1$. Given the end-of-period assets $A_t$ and the gross interest rate $R>0$, the agent's cash on hand at the beginning of period $t+1$ before the government transfer is $Z_{t+1}=RA_{t}+Y_{t+1}$. This is the amount entering the means-tested government transfer program. The government guarantees a minimum consumption level $\underline{x}>0$ to the agent, so that the cash on hand at the beginning of period $t+1$ after the government transfer is
\begin{equation}
    \label{eq: true transition}
    X_{t+1} = \max\{Z_{t+1},\underline{x}\} = \max\{RA_{t}+Y_{t+1},\underline{x}\}.
\end{equation}
Uncertainty enters through the i.i.d. innovations $\{\ve_{t}\}_{t=2}^{T}$
taking values in $\R^n$.
At the beginning of period $t+1$ the innovation $\ve_{t+1}$ is realized,
and the state moves according to
\begin{equation}
    \label{eq: state transition}
    S_{t+1} = g_t(S_t,\ve_{t+1}),\quad Y_{t+1} = h_{t+1}(S_{t+1}),
\end{equation}
where the transition map
$g_t:\R^k\times\R^n\rightarrow\R^k$ advances the exogenous Markov state,
and the income map
$h_{t+1}:\R^k\rightarrow\R$ converts the new state into net income.

For any initial date $t\in\{1,\ldots,T\}$, a Markov consumption policy
$\pi=(\pi_t,\ldots,\pi_T)$ is admissible if, for every
$\tau=t,\ldots,T$, consumption $C_\tau=\pi_\tau(X_\tau,S_\tau)$ depends
only on the observed state $(X_\tau,S_\tau)$ and satisfies
$0\leqslant C_\tau\leqslant X_\tau$.
We denote this set of admissible policies by $\Pi_t$.
In the simple case of no bequest motives or
any other additional terminal utility,
the period-$T$ policy is $C_T = X_T$ and the terminal value is $V_T(x,s)=u(x)$.

With time-separable preferences and a discount factor $\beta\in(0,1)$,
the continuation utility for a policy $\pi\in\Pi_t$
and the value function of the problem are given by
\begin{equation}
    \label{eq: policy welfare}
    V_t^\pi(x,s)
    =\mathbb E^\pi\!\left[
        \left.\sum_{\tau=t}^{T}\beta^{\tau-t}
        u(C_\tau)\,\right|\,X_t=x,S_t=s
        \right],\quad
    V_t(x,s)=\sup_{\pi\in\Pi_t}V_t^\pi(x,s).
\end{equation}
According to standard dynamic programming theory
the value function $V_t(x,s)$ satisfies
the Bellman equation\footnote{
    In \eqref{eq: stochastic bellman}
    the date-$t$ arguments are observed when the action
    is chosen, while the date-$(t+1)$ quantities inside
    the conditional expectation are random.}
\begin{equation}
    \begin{aligned}
        \label{eq: stochastic bellman}
        V_t(x_t,s_t)
                     & = \max_{c_t}\Big\{u(c_t)
        +\beta\,\mathbb E\big[V_{t+1}(X_{t+1},S_{t+1})
        \,\big|\,S_t=s_t\big]\Big\},                                        \\
        \text{s.t.}\quad
        0            & \leqslant c_t\leqslant x_t,                          \\
        X_{t+1}      & = \max\{R(x_t-c_t)+h_{t+1}(S_{t+1}),\underline{x}\}, \\
        S_{t+1}      & = g_t(s_t,\ve_{t+1}),                                \\
        V_T(x_T,s_T) & = u(x_T)
        \quad\text{for all } t\in\{1,\ldots,T-1\}, \; (x_T,s_T)\in\R_+\times\R^k.
    \end{aligned}
\end{equation}
We consider three special cases of \eqref{eq: stochastic bellman} in this paper.
For each example below we build the corresponding PTD and EGM solvers and an independent simulator: given a group of agents and a realization of the innovation series $\{\ve_t\}_{t=2}^{T}$ for each agent, the simulator generates the consumption--saving paths using the transition rules \eqref{eq: true transition}.

\begin{example}[i.i.d.]
    \label{ex: i.i.d.}
    $n=k=1$ with $s_t=\varepsilon_t=\log Y_t$,
    $g_t(s,\varepsilon)=\varepsilon$, and $h_t(s)=\exp(s)$:
    income is i.i.d. lognormal and normalized to mean one,
    \begin{equation}
        \log Y_t\sim\mathcal N(\mu,\sigma^2),\qquad
        \mu=-\frac{\sigma^2}{2},
        \label{eq: i.i.d. lognormal}
    \end{equation}
    so $\mathbb E[Y_t]=1$.
    This is the income process of
    the discrete-continuous dynamic-choice benchmark of
    \citet{iskhakov2017endogenous}.
\end{example}

\begin{example}[AR1]
    \label{ex: ar1}
    $n=k=1$ with $s_t=\ell_t=\log Y_t$,
    $g_t(\ell,\varepsilon)=\rho\ell+\sigma_\eta\varepsilon$, and
    $h_t(\ell)=\exp(\ell)$:
    \begin{equation}
        \ell_{t+1}=\rho\ell_t+\sigma_\eta\varepsilon_{t+1},
        \qquad \varepsilon_{t+1}\sim\mathcal N(0,1),
        \qquad Y_t=\exp(\ell_t),
        \label{eq: scalar ar1}
    \end{equation}
    with $0<\rho<1$.  Here $\sigma_\eta$ is the innovation standard
    deviation.  This is
    the workhorse persistent-income specification of the
    heterogeneous-agent literature with social insurance,
    as suggested by \citet{krusell1998income}.
\end{example}

\begin{example}[HSZ]
    \label{ex: hsz}
    $n=k=2$ with $\vs_t=[e_t,m_t]'$ and independent standard-normal
    innovations $\ve_t=[\varepsilon^e_t,\varepsilon^m_t]'$.  Both
    components are stationary AR(1) processes in logs,
    \begin{equation}
        \label{eq: hsz income processes}
        \begin{aligned}
            e_{t+1} & =\mu_e+\rho_e(e_t-\mu_e)+\sigma_e\varepsilon^e_{t+1},
            \qquad \varepsilon^e_{t+1}\sim\mathcal N(0,1),                  \\
            m_{t+1} & =\mu_m+\rho_m(m_t-\mu_m)+\sigma_m\varepsilon^m_{t+1},
            \qquad \varepsilon^m_{t+1}\sim\mathcal N(0,1),                  \\
            y_t     & =\exp(e_t)-\exp(m_t),
        \end{aligned}
    \end{equation}
    with $0<\rho_e<1$ and $0<\rho_m<1$.  The two innovations
    $\varepsilon^e_{t+1}$ and $\varepsilon^m_{t+1}$ are independent of
    each other and over time.  Here $\mu_e$ and $\mu_m$ are
    the stationary means; $\sigma_e$ and $\sigma_m$ are the innovation
    standard deviations of the two components.  We interpret $e_t$ as log
    earnings and $m_t$ as log medical expenditure, so net income is their
    level difference and can be negative.  This is a stylized version of the earnings
    and medical-expenditure processes in
    \citet*{hubbard1995precautionary}, and we label the example HSZ after
    the authors' initials.
\end{example}

  \section{Policy-Tree Descendant Algorithm for Deterministic Models}
  \label{sec: deterministic solver}

In this section we focus on the deterministic model,
where non-convexity manifests itself
in the accumulation and multiplication of kinks and discontinuities
in the course of backward induction.
As \citet{iskhakov2017endogenous} explain,
in the absence of stochastic elements
in the intertemporal budget constraint
it becomes possible to predict the exact level of wealth in period $t$
that brings the agent to a kink point in period $t+1$,
so every regime switch at $t+1$ is reflected back into period $t$,
and recursively into all earlier periods.
This reflection mechanism is also what gives the discontinuous policy function
its tree structure, and it is the foundation of the PTD algorithm.
The next section extends the algorithm to stochastic problems.

\subsection{Constructing the policy tree}
\label{subsec: main ideas for deterministic solver}

Consider the simplest deterministic version of the consumption--saving problem with a safety net in \Cref{sec: model}, where the income sequence $\{y_t\}_{t=2}^{T}$ is fixed and known to the agent from the start, and the gross return $R$ is also fixed.  Given consumption $c_t$, next-period cash on hand evolves as
\[
    x_{t+1}=\max\{R(x_t-c_t)+y_{t+1},\underline{x}\}.
\]
The Bellman equation is given by
\begin{equation}
    \label{deterministic bellman}
    \begin{aligned}
        v_t(x_t)
                   & = \max_{0 \leqslant c_t \leqslant x_t} \Big\{ u(c_t) + \beta v_{t+1}
        \big(\max \big[R (x_t - c_t) + y_{t+1}, \underline{x}\big] \big) \Big\},          \\
        v_{T}(x_T) & = u(x_T)
        \quad\text{for all } t\in\{1,\ldots,T-1\}, \; x_T \geqslant 0.
    \end{aligned}
\end{equation}
We use the lowercase $v$ for the deterministic value function, which serves
as a building block for the extensions to the stochastic model
in the next section.

\begin{figure}[tbp]
    \centering
    \includegraphics[width=0.9\textwidth]{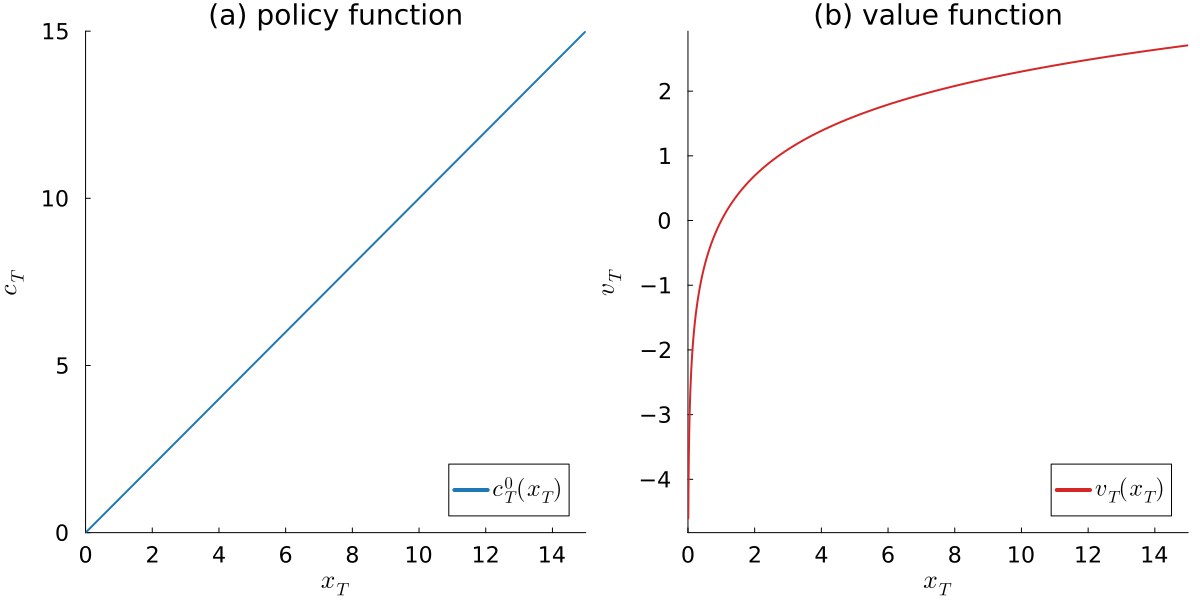}
    \caption{Policy and value functions at $T$}
    \label{fig: policy T}
    \fnote{Notes: Panel~(a) shows the terminal policy $c^{0}_{T}(x_T)=x_T$
        and panel~(b) the terminal value $v_{T}(x_T)=u(x_T)$.
        Illustrations use the parameterization with $u(x)=\log(x)$, $T=50$, $\beta = 0.98$, $\gamma = 1$, $R=1.1$, $\underline{x}=3$, $y_{t} = 1$ for all $t \in \{2, \dots, T\}$.}
\end{figure}

Following the backward induction algorithm
to compute the optimal policy and value functions
starting from the terminal period $T$,
we note that, in the absence of additional terminal utility,
the agent simply consumes all her cash on hand and thus $c_T(x_T) \equiv c^{0}_T(x_T) = x_T$ for all $x_T \in \R_{+}$.
Hereafter we use the superscript ``$0$'' to denote the policy of consuming all available wealth.
The policy function and value function at $t=T$ are illustrated in \Fref{fig: policy T}.

\begin{figure}[tbp]
    \centering
    \includegraphics[width=0.9\textwidth]{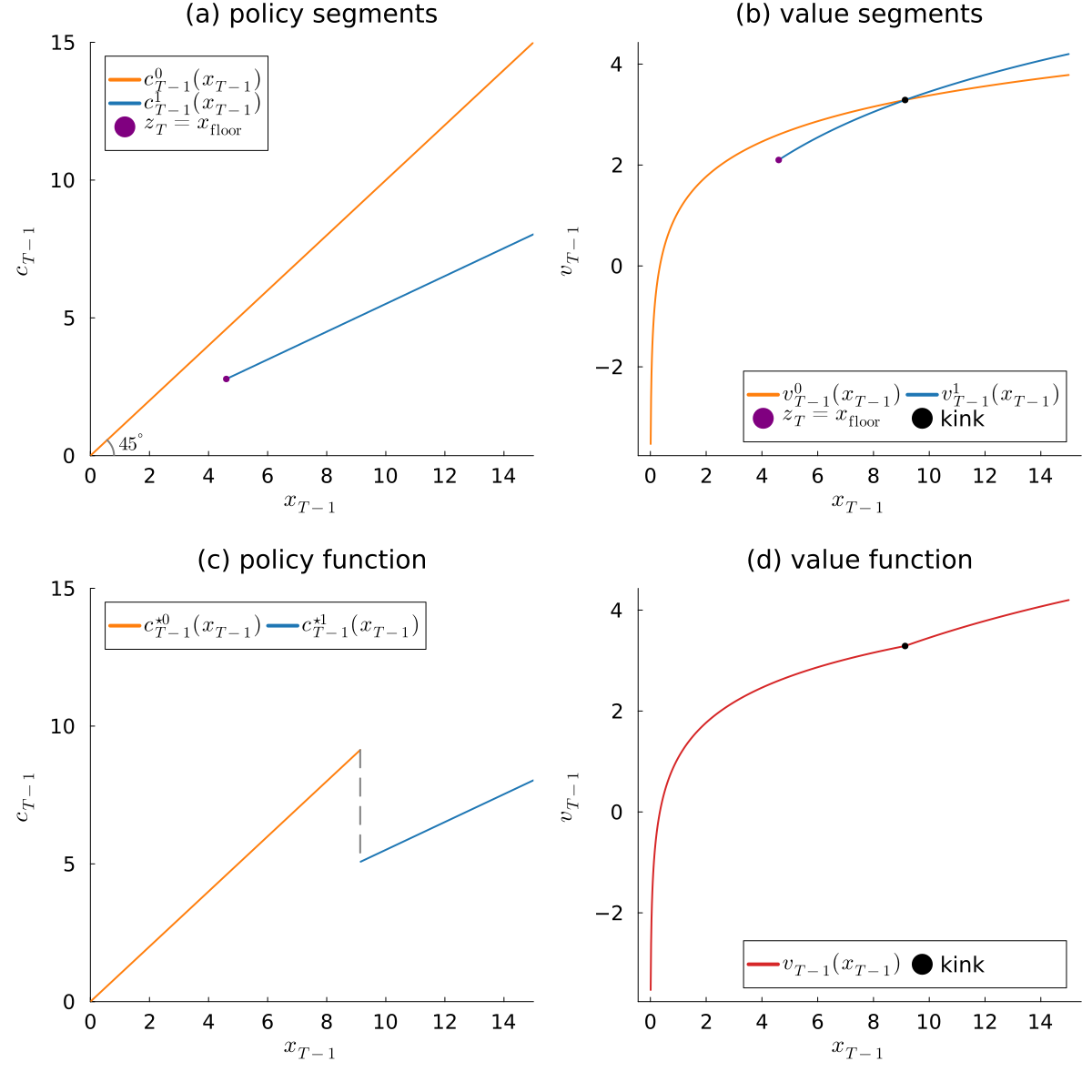}
    \caption{Policy and value segments and functions at $T-1$}
    \label{fig: policy T-1}
    \fnote{Notes: Panel~(a) shows the two policy segments $c^0_{T-1}$ and $c^1_{T-1}$, panel~(b) shows the two value segments $v^0_{T-1}$ and $v^1_{T-1}$, panel~(c) shows the optimal policy function $c^{\star}_{T-1}$, and panel~(d) shows the optimal value function $v_{T-1}$. The model is parameterized as in \Fref{fig: policy T}.}
\end{figure}

In the next-to-last period $T-1$, the agent's problem is more complicated. The policy $c^0_{T-1}(x_{T-1}) = x_{T-1}$ is a feasible choice, but for larger values of $x_{T-1}$ it may be optimal to save some of the wealth for the terminal period and stay above the safety net $\underline{x}$.
This interior solution is characterized by the first-order condition taking the form of the Euler equation
\begin{equation}
    \label{eq: Euler T-1}
    u^{\prime} \big(c^1_{T-1}(x_{T-1})\big)
    = \beta R u^{\prime} \big(c^0_{T}(z_{T})\big),
\end{equation}
where $z_T = R (x_{T-1} - c_{T-1}) + y_{T}$,
and we use superscript ``$1$'' to
denote the policy $c^1_{T-1} \equiv M c^0_{T}$ that is
derived from the policy $c^0_{T}$
using the Euler equation \eqref{eq: Euler T-1}.
The latter defines the \emph{descendant operator} $M$
that maps $c^0_{T}$ to $c^1_{T-1}$.\footnote{
    In most typical cases when the marginal utility is invertible as with EGM,
    the operator $M$ can be implemented in closed form;
    we give a formal definition in the next subsection.}
The descendant operator $M$ is a piecewise implementation of
the Coleman--Reffett operator \citep[Section~8.3.3.3]{sargent2026dynamic}.
Since $c^1_{T-1}$ is derived purely from the Euler equation and pinned down by
$c^0_{T}$, we call $c^1_{T-1}$ the ``child policy'' of the ``parent policy''
$c^0_{T}$.

Panel~(a) in \Fref{fig: policy T-1} illustrates the two available policies $c^0_{T-1}$ and $c^1_{T-1}$, which we refer to as \emph{policy segments}.
To determine the optimal consumption for all values of wealth, the agent has to determine the ``switching point'' between the two policy segments.
This amounts to comparing the two segments of the value correspondence that are supported by the two policy segments, as shown in panel~(b) in \Fref{fig: policy T-1}.
The \emph{value segments} derived from the two policy segments are
\begin{equation*}
    \begin{aligned}
         & v^0_{T-1}(x) = u \big(c^{0}_{T-1}(x)\big)
        + \beta v_{T}\big(\max\{y_T,\underline{x}\}\big), \\
         & v^1_{T-1}(x) = u \big( c^{1}_{T-1}(x) \big)
        + \beta v_{T}\Big( R \big(x - c^{1}_{T-1}(x)\big) + y_{T} \Big),
    \end{aligned}
\end{equation*}
with the switching point given by $x$ that satisfies $v^0_{T-1}(x) = v^1_{T-1}(x)$.
This point becomes the kink point of the value function
as shown in panel~(d) in \Fref{fig: policy T-1},
and also determines the \emph{domains} where each of the policy segments is optimal.
The resulting policy function $c^{\star}_{T-1}$ shown in panel~(c) in \Fref{fig: policy T-1} is the collection of the two refined segments $c^{\star 0}_{T-1}$ and $c^{\star 1}_{T-1}$, whose domains partition $\R_{+}$.\footnote{
    At their shared boundary policy segments by definition yield the same value.
    Our numerical implementation enforces the save-more rule, which selects the lower consumption; in the resulting collection this is the segment to the right. This implies that the resulting consumption policy function is right-continuous.
}

\Fref{fig: policy T-1} also reveals an interesting feature of the consumption--saving model with social insurance:
there is an interval of wealth where the choice of positive savings (interior solution) is dominated by the corner solution of consuming all wealth and relying on the consumption floor in the next period (corner solution), signifying the existence of the ``poverty trap''.
The typical kink at the 45-degree line in the policy function that is present in consumption--saving models with credit constraints is replaced here by a discontinuity, see panel~(c).

\begin{figure}[tbp]
    \centering
    \includegraphics[scale=1.0]{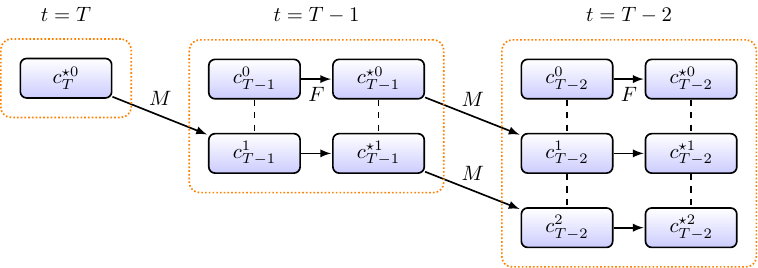}
    \caption{Policy tree in the last three periods}
    \label{fig: policy tree}
    \fnote{Notes: The diagram shows the descendance structure of the policy segments in the last three periods.}
\end{figure}

\begin{figure}[tbp]
    \centering
    \includegraphics[width=0.9\textwidth]{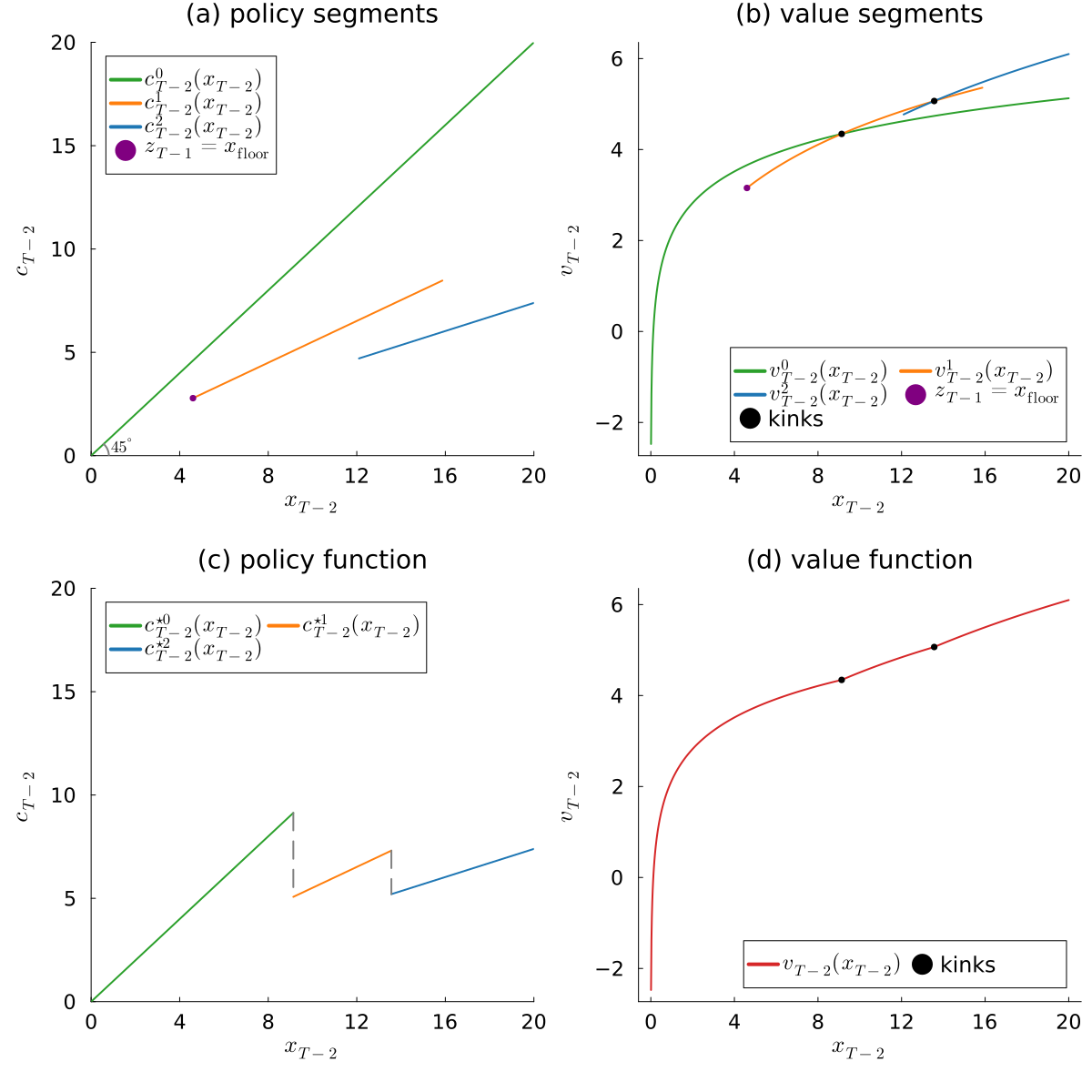}
    \caption{Policy and value functions at $T-2$}
    \label{fig: policy T-2}
    \fnote{Notes: Panel~(a) shows the three policy segments $c^0_{T-2}$, $c^1_{T-2}$, and $c^2_{T-2}$, panel~(b) shows the three value segments $v^0_{T-2}$, $v^1_{T-2}$, and $v^2_{T-2}$, panel~(c) shows the optimal policy function $c^{\star}_{T-2}$, and panel~(d) shows the optimal value function $v_{T-2}$. The model is parameterized as in \Fref{fig: policy T}.}
\end{figure}

The solution to the agent's problem at $T-2$ follows the same logic.
The policy segment $c^0_{T-2}$ of consuming the entire cash on hand
is feasible as before, and the interior solution may be derived from
either of the two policy segments at $T-1$ using the Euler equation. This exhausts the possibilities, and thus the optimal policy at $T-2$ is contained within the three policy segments $c^0_{T-2}$, $c^1_{T-2}$, and $c^2_{T-2}$, two of which are descendants of the two refined segments at $T-1$.
The descendance structure of policy segments is illustrated
in \Fref{fig: policy tree}:
at each period, the operator $M$ produces descendants, and the default
$c^0(\cdot)$ segment is added to the collection.
The \emph{fusion operator} $F$ then refines the domains of these policy
segments by comparing their associated value segments and combines the
refined segments into the optimal policy function.
The refined segments are denoted with the superscript ``$\star$''.
\Fref{fig: policy tree} illustrates the first three steps of backward induction but the same logic applies to all periods, and the resulting structure is a tree of policy segments that is traversed in the PTD algorithm.

\Fref{fig: policy T-2} illustrates the operations in period $T-2$ step-by-step.  Panel~(a) shows the two policy segments derived from optimal consumption at $T-1$ using the appropriate Euler equation
$u^{\prime} \big(c^j_{T-2}(x_{T-2})\big)
    = \beta R u^{\prime} \big(c^{\star j-1}_{T-1}(z_{T-1})\big)$ for $j\in\{1,2\}$;
panel~(b) shows the value segments computed from the corresponding policy segments.
We now observe two crossing points, resulting in two kinks on the value function in panel~(d) and two discontinuities in the resulting policy function shown in panel~(c).  The optimal policy function $c^{\star}_{T-2}$ is the collection of the three refined segments $c^{\star 0}_{T-2}$, $c^{\star 1}_{T-2}$, and $c^{\star 2}_{T-2}$, whose domains partition $\R_{+}$.

The fusion operator $F$ can be more complicated in the general case,
where some policy segments may be completely dominated by others.
We formally define the descendant operator $M$, the
fusion operator $F$,
and describe the full policy descendant algorithm next.


\subsection{PTD algorithm for models with piecewise-affine policies}
\label{subsec: deterministic ptd}

The construction of \Cref{subsec: main ideas for deterministic solver}
used a handful of structural properties of the safety-net model:
marginal utility could be inverted in closed form, the intertemporal
budget was affine in savings up to the single kink created by the floor,
and the constraint boundaries were affine.  In this section we state these
properties formally and develop the PTD algorithm.
The safety-net model \eqref{deterministic bellman} serves as a running
example, illustrating the definitions and operators.
Consider the deterministic finite-horizon problem
\begin{equation}
    \label{eq: class problem}
    v_t(x)=\max_{0<c\leq x}
    \{u(c)+\beta v_{t+1}(f_t(x-c))\},\qquad x>0,\quad t<T,
\end{equation}
where $x$ is a scalar wealth state, consumption is positive and saving is
nonnegative, the transition $f_t$ maps end-of-period savings $a=x-c$ into next-period
wealth, and the terminal payoff $v_T$ is given.
At positive wealth, the safety-net model \eqref{deterministic bellman} is the special case
of \eqref{eq: class problem} with
$f_t(a)=\max\{Ra+y_{t+1},\underline{x}\}$ and $v_T=u$, so that
$c_T^{\star}(x)=x$.
Throughout, $c_t^{\star}$ denotes the \textit{policy function} at period $t$.

We first state the structural assumptions under which the Euler equation
maps affine parent policies into affine descendants.
We assume that the consumption utility is in the
hyperbolic absolute risk aversion (HARA) class, which is widely used in
theoretical and empirical economics and includes CRRA utility as a special
case.
See \citet[Section~1.3]{campbell2018financial} for an introduction
to HARA utility.

\begin{assumption}[affine primitives and regularity]
    \label{asmp: pa class}
    The horizon is finite, $0<\beta<1$, and problem
    \eqref{eq: class problem} satisfies:
    \begin{enumerate}[label=(\roman*)]
        \item the utility function $u$ is strictly increasing, strictly
              concave and twice continuously differentiable on
              $\R_{++}$,
              with affine positive risk tolerance
              (HARA): $-u'(c)/u''(c)=\tau_0+\tau_1c$;
        \item each transition $f_t$ is continuous, nondecreasing, and
              piecewise affine with finitely many branches, with
              $f_t(0)>0$;
        \item at every date and every positive wealth level,
              optimal consumption choices exist.  On each compact interval
              of positive wealth, all such choices lie in a common compact
              subset of $\R_{++}$;
        \item the terminal policy $c_T^\star$ has finitely many affine pieces
              with nonnegative slopes and never jumps up, and $v_T$ is
              continuous with one-sided derivatives
              $v_T'(x\pm)=u'\big(c_T^\star(x\pm)\big)$.
    \end{enumerate}
\end{assumption}

In \Cref{asmp: pa class}, condition (i) makes the deterministic Euler
relation affine in current and next-period consumption.  Condition (ii)
imposes transition regularity.  Condition (iii) assumes that optima are
attained and optimal consumption is locally bounded away from zero; it
rules out a binding nonnegativity constraint on consumption, which, like
any binding constraint other than $c\leq x$, would break the link between
the marginal value of wealth and marginal utility used below.
Condition (iv) requires the terminal period to have the properties that
backward induction preserves at every earlier date
(\Cref{lemma: envelope}).  The Euler
equation is a necessary condition at interior optima where both the
transition and the continuation value are differentiable.
Condition (iii) is the only one that refers to the solution, and it is
implied by the others under the Inada condition.  Here and below, proofs
are collected in \Cref{Appendix: proofs} unless given in
the text.

\begin{lemma}[Inada]
    \label{lemma: inada}
    If $u'(0+)=+\infty$ and $c_T^\star(x)>0$ for all $x>0$, then conditions
    (i), (ii) and (iv) of \Cref{asmp: pa class} imply condition (iii).
\end{lemma}

The illustration model satisfies \Cref{asmp: pa class} whenever
$\underline x>0$: CRRA utility has $\tau_0=0$, $\tau_1=1/\gamma$ and
$u'(0+)=+\infty$; the transition $f_t(a)=\max\{Ra+y_{t+1},\underline x\}$
is continuous, nondecreasing and piecewise affine with $f_t(0)>0$; the
terminal policy $c_T^\star(x)=x$ and value $v_T=u$ satisfy (iv); and (iii)
follows from \Cref{lemma: inada}.
More generally, the class admits any transition that is continuous and
piecewise affine in savings, such as progressive tax brackets and tapered
means-tested transfers, as well as bequest motives of the form discussed in
\cref{fn: bequest} (page~\pageref{fn: bequest}).

For a gross discounted return $\theta>0$, define the inverse-Euler map
$\psi_\theta(c):=(u')^{-1}(\theta u'(c))$, so that
$u'(\psi_\theta(c))=\theta u'(c)$.
Integrating the HARA identity $(\log u')'=-1/(\tau_0+\tau_1c)$
between $c$ and $\psi_\theta(c)$ gives
\[
    \log\theta
    =\log\frac{u'(\psi_\theta(c))}{u'(c)}
    =-\int_c^{\psi_\theta(c)}\frac{ds}{\tau_0+\tau_1s}.
\]
Evaluating this integral yields
\begin{equation}
    \label{eq: inverse Euler map}
    \psi_\theta(c)=
    \begin{cases}
        c-\tau_0\log\theta,                              & \tau_1=0,   \\
        (c+\tau_0/\tau_1)\theta^{-\tau_1}-\tau_0/\tau_1, & \tau_1\ne0.
    \end{cases}
\end{equation}
Thus, $\psi_\theta(c)=p_\theta+q_\theta c$ with $q_\theta>0$;
the inverse-Euler map is an affine function of consumption in the next period.

These assumptions and the affine inverse-Euler relation concern deterministic models.
Under uncertainty, \citet{carroll_concavity_1996} show that HARA preferences
can generate strictly concave consumption policies.
However, the affine inverse-Euler map serves as the computational
engine of the deterministic PTD solver, which in turn supports
the simulation-based stochastic methods of
\Cref{sec: stochastic ptd}.
We now introduce the basic building block of PTD: the policy segment.

\begin{definition}
    \label{def: policy collection}
    A \textit{policy segment} $c^{k}_{t}$ at period $t$ is a continuous
    function $c^{k}_{t}: D \rightarrow \R_{+}$, where $D$ is a
    nondegenerate interval closed relative to $\R_{++}$, with strictly
    positive consumption on its interior.
    Its \textit{refinement} $c^{\star k}_{t}$ is the restriction of
    $c^{k}_{t}$ to the closure in $D$ of a maximal nondegenerate interval
    on which it coincides with the optimal policy.
    A \textit{policy collection} $\mathbf{c}_t
        = \{c^{\star 0}_{t}, c^{\star 1}_{t}, \dots, c^{\star n}_{t}\}$
    at period $t$ is a finite ordered set of nonempty affine refinements,
    whose domains abut,
    \begin{equation*}
        \sup \dom(c^{\star i}_{t}) = \inf \dom(c^{\star i+1}_{t})
        \quad \text{for all } i \in \{0, 1, \dots, n-1\},
    \end{equation*}
    and cover $\R_{++}$, so that at every
    wealth level in that domain the optimal policy
    satisfies $c^{\star}_{t}(x) = c^{\star k}_{t}(x)$ for some
    $k \in \{0, 1, \dots, n\}$.
\end{definition}

By construction the domains of two distinct refinements in a policy
collection share at most one point.
The policy collection is the data structure that represents the policy
function, and it makes the evaluation of both the policy and the value
functions immediate.
Evaluating $c^{\star}_{t}(x)$ amounts to locating the single segment of
$\mathbf{c}_t$ whose domain contains $x$ and returning its value at $x$; at a
shared boundary the segment to the right is selected, which makes
$c^{\star}_{t}$ right-continuous, consistently with the save-more tie rule.
Evaluating $v_t(x)$ requires no separate object either: the deterministic
problem is solved forward along the optimal path, accumulating
\begin{equation}
    \label{eq: path terminal value}
    v_t(x)=\sum_{j=t}^{T-1}\beta^{j-t}u(c_j)
    +\beta^{T-t}v_T(x_T),\qquad
    x_{j+1}=f_j(x_j-c_j),
\end{equation}
where $x_t=x$ and at each step $c_j$ is read off the period-$j$ policy
collection.
Notice that we never ``save'' the value function on grids, so no
interpolation or extrapolation is needed within the solved domains.
This feature distinguishes our algorithm from existing methods for
solving non-convex dynamic optimization problems.

By \Cref{asmp: pa class}(ii) each transition $f_{t-1}$ is affine on
finitely many maximal intervals of savings, its \textit{branches}: on
branch $i$ we write $f_{t-1}(a)=R_i a+y_i$ for $a$ in the closed cell
$A_i$.  In the illustration model $f_{t-1}$ has two branches, the
safety-net branch with $R_i=0$ and the unconstrained branch with slope $R$.

\begin{definition}
    \label{def: child policy}
    Fix a positive-slope branch $f_{t-1}(a)=R_i a+y_i$ on cell $A_i$.
    The \textit{child policy segment} $c^{k+1}_{t-1}$ of a nondecreasing
    policy segment $c^{k}_{t}$ satisfies, with
    $z^k_t(x) := R_i \big( x-c^{k+1}_{t-1}(x) \big) + y_i$,
    \begin{align*}
        0<c^{k+1}_{t-1}(x) & <x,
                           & x - c^{k+1}_{t-1}(x)                   & \in \operatorname{int}A_i,                           \\
        z^k_t(x)           & \in \operatorname{int}\dom(c^{k}_{t}),
                           & u^{\prime}\big(c^{k+1}_{t-1}(x)\big)   & = \beta R_i u^{\prime}\big(c^{k}_{t}(z^k_t(x))\big),
    \end{align*}
    on the interior of its domain.  Outside this domain, no consumption
    choice satisfies all four conditions simultaneously.
    We call $c^k_t$ the \textit{parent policy segment} of $c^{k+1}_{t-1}$.
\end{definition}

The first two conditions of \Cref{def: child policy} restrict the child
policy segment to feasible consumption and to savings for which the chosen
branch of the transition is the active one; the domain requirement ensures
that the agent's next-period wealth is in the domain of the parent policy
$c^{k}_{t}$; and the last condition is the Euler equation along the
branch.  In the illustration model the unconstrained branch is the only
positive-slope branch, and on the child's interior the four conditions
specialize to $0<c^{k+1}_{t-1}(x)<x$, the slack floor condition
$z^k_t(x)>\underline{x}$, the parent-domain interior requirement, and the
Euler equation with gross return $R$.

We now introduce the descendant operator $M$, which constructs a child
policy segment from its parent.

\begin{definition}
    \label{def: descendant operator}
    The \textit{descendant operator} $M$ maps a policy segment $c^{k}_{t}$ at
    period $t\in\{2,\dots,T\}$ into its child policy segment at period
    $t-1$ along the given branch of
    $f_{t-1}$, $M(c^{k}_{t}) = c^{k+1}_{t-1}$, and returns the
    empty segment when no nondegenerate child exists.
\end{definition}

To implement the descendant operator $M$,
we first show a very useful property of $M$: within the class of
\Cref{asmp: pa class}, descending preserves affinity.

\begin{theorem}
    \label{thm: affine cps}
    Under \Cref{asmp: pa class}, for any $t \in \{2, \dots, T\}$ and any
    positive-slope branch $f_{t-1}(a)=R_ia+y_i$, the descendant operator $M$
    maps an affine parent $c^{k}_{t}(x')=b_0+b_1x'$ with $b_1\geqslant0$ into
    the affine child
    \begin{equation}
        \label{eq: general child coefficients}
        c^{k+1}_{t-1}(x)=d_0+d_1x,\qquad
        d_0=\frac{p+q(b_0+b_1y_i)}{1+q b_1R_i},\qquad
        d_1=\frac{q b_1R_i}{1+q b_1R_i}\in[0,1),
    \end{equation}
    whenever the child is nonempty, where $\psi_{\beta R_i}(c)=p+qc$ is
    the inverse-Euler map \eqref{eq: inverse Euler map} with
    $\theta=\beta R_i$.
\end{theorem}

For the illustration model, CRRA marginal utility is
$u^{\prime}(c)=c^{-\gamma}$, including the logarithmic case $\gamma=1$, so
$\psi_{\beta R}$ is proportional, with $p=0$ and
$q=\kappa:=(\beta R)^{-1/\gamma}$, and
\eqref{eq: general child coefficients} specializes to
\begin{equation}
    \label{eq: exact child coefficients}
    c^{k+1}_{t-1}(x)=d_0+d_1x,\qquad
    d_0=\frac{\kappa(b_0+b_1y_t)}{1+\kappa b_1R},\qquad
    d_1=\frac{\kappa b_1R}{1+\kappa b_1R}.
\end{equation}

By \Cref{asmp: pa class}(iv) and repeated application of
\Cref{thm: affine cps}, all policy segments descended from the terminal
``roots'' are affine functions.\footnote{\label{fn: bequest}
    In particular, a bequest term in the final-period utility function
    as in \citet{de2010elderly} is admissible when the resulting terminal
    policy and value satisfy \Cref{asmp: pa class}(iv).  This holds, for
    example, whenever $v_T(x)=\max_{0<c\leq x}\{u(c)+W(x-c)\}$ for a
    continuous nondecreasing bequest function $W$ with a piecewise-affine
    maximizer.
}
Accordingly, we use a tuple $c^{k}_t := (x_L, ~x_R, ~b_0, ~b_1)$ to represent
an affine policy segment, where $x_L=\inf\dom(c^{k}_t)$,
$x_R=\sup\dom(c^{k}_t)$, and
$c^{k}_t(x) = b_0 + b_1 x$ for all $x \in \dom(c^{k}_t)$; this is the
representation used in all the algorithms below.  Endpoint values are
one-sided limits; only feasible endpoint actions are evaluated.

Since the child policy segment is an affine function, we only need to pin
down the two endpoints of its domain and its affine coefficients, both
available in closed form from \eqref{eq: general child coefficients} and
the inverse-Euler map \eqref{eq: inverse Euler map}.
The next-period states $x'$ reachable by the child form an interval: the
intersection of the parent's domain with the image of the branch cell
under $a\mapsto R_i a+y_i$ and with the image of the feasibility
restrictions, all of which have affine
descriptions.  In the illustration model, a state $x'$ reachable by the
child must lie between the parent's domain endpoints
$x_L$ and $x_R$, nonnegative saving requires $x'\geqslant y_t$, and the
safety net requires $x'\geqslant\underline{x}$, so the closure of the
reachable parent interval is
\begin{equation}
    \label{eq: reachable parent interval}
    [x'_L,x'_U]=[\max\{x_L,y_t,\underline{x}\},x_R].
\end{equation}
The operator returns no child when $x'_U\leqslant x'_L$.
Otherwise, the exact inverse state map---for the illustration model
\begin{equation}
    \label{eq: exact child state map}
    \chi(x')=\frac{x'-y_t}{R}+\kappa(b_0+b_1x'),
\end{equation}
and in general
$\chi(x')=(x'-y_i)/R_i+\psi_{\beta R_i}(b_0+b_1x')$---is strictly
increasing and maps the reachable parent interval's endpoints to the
child's domain endpoints $\chi(x'_L)$ and $\chi(x'_U)$, with
$\chi(+\infty)=+\infty$.
\Cref{alg: M} collects these steps for the illustration model.

\begin{algorithm}[htbp]
    \caption{Exact descendant operator $M$ (illustration model)}
    \label{alg: M}
    \SetKwInOut{Input}{Input}
    \SetKwInOut{Output}{Output}
    \Input{
        parent policy segment $c^{k}_{t}\equiv(x_L,x_R,b_0,b_1)$;
        $\beta$, $\gamma$, $R$, $y_t$, and $\underline{x}$;
    }
    \Output{child policy segment $c^{k+1}_{t-1}$, or the empty segment;}

    $\kappa \gets (\beta R)^{-1/\gamma}$\;
    $x'_L \gets \max\{x_L,y_t,\underline{x}\}$,
    $x'_U \gets x_R$\tcp*{reachable parent interval}

    \If{$x'_U \leqslant x'_L$}{
        \Return{the empty segment}\;
    }

    $d_1 \gets \dfrac{\kappa b_1R}{1+\kappa b_1R}$,
    $d_0 \gets \dfrac{\kappa(b_0+b_1y_t)}{1+\kappa b_1R}$
    \tcp*{exact inverse-Euler coefficients}

    Define $\chi(x')\gets \dfrac{x'-y_t}{R}+\kappa(b_0+b_1x')$\;
    $\hat x_L \gets \chi(x'_L)$,
    $\hat x_R \gets \chi(x'_U)$,
    using one-sided endpoint limits and $\chi(+\infty)=+\infty$\;

    \Return{$c^{k+1}_{t-1}\equiv(\hat x_L,\hat x_R,d_0,d_1)$}\;
\end{algorithm}

Now we show that the child policy segments, complemented by a small
model-specific list of \emph{corner candidates}, exhaust the optimal
policy.  A corner candidate is an affine policy segment obtained by
holding saving at zero, $c(x)=x$, or at a nonnegative kink $\bar a$
of the transition $f_{t-1}$, $c(x)=x-\bar a$.
Under \Cref{asmp: pa class} all of these are affine with nonnegative
slopes, and there are finitely many of them.

\begin{theorem}
    \label{thm: policy child}
    Under \Cref{asmp: pa class}, for any $t \in \{2, \dots, T\}$ and $x>0$,
    given all child policy segments generated by the parent policy
    collection $\mathbf{c}_t$, the optimal policy $c^{\star}_{t-1}$
    coincides at $x$ with one of these children or a corner candidate.
    In the illustration model \eqref{deterministic bellman}, the only
    corner candidate that can be optimal is the consume-all segment
    $c(x)=x$.
\end{theorem}

The policy children and corner candidates thus contain all the information
needed for the optimal policy function; what remains is to refine their domains.

\begin{definition}
    \label{def: value segment}
    For a candidate policy segment $c^k_t$, its \textit{value segment}
    $v^k_t$ gives the discounted lifetime utility obtained by following
    $c^k_t$ in period $t$ and the optimal policy thereafter.  It is defined on
    the feasible part of $\dom(c^k_t)$, where $0<c^k_t(x)\leq x$, by
    \begin{equation}
        \label{eq: value segment}
        v^k_{t}(x) := u\big(c^k_{t}(x)\big) +
        \beta v_{t+1}\big( f_t( x - c^k_{t}(x) ) \big),
    \end{equation}
    where $f_t$ is the transition rule mapping current savings to
    next-period wealth.
\end{definition}

\begin{definition}
    \label{def: fusion operator}
    For any $t \in \{1, \dots, T-1\}$, the \textit{fusion operator} $F$ maps a
    finite set of affine candidate policy segments $\{c^{k}_{t}\}_{k=0}^{n}$ at
    period $t$, together with the next-period value function $v_{t+1}$, into
    the policy collection
    $F\big(\{c^{k}_{t}\}_{k=0}^{n}; v_{t+1}\big) = \mathbf{c}_t$.
    It refines the domains of the policy children and corner candidates
    to the intervals on which they are optimal.
\end{definition}

Before we discuss how to implement the fusion operator $F$, we establish
the properties of the candidates that simplify it.

\begin{theorem}
    \label{thm: nondecreasing a}
    Under \Cref{asmp: pa class}, for any $t \in \{1, \dots, T-1\}$, let
    $a^{\star}_{t}(x) := x-c^{\star}_{t}(x)$ denote the selected optimal
    end-of-period asset, with the larger asset selected when maximizers tie.
    Then $a^{\star}_{t}(x)$ is nondecreasing in $x$.\footnote{
        Note that this result requires neither the HARA nor the
        piecewise-affine conditions of \Cref{asmp: pa class}, nor
        concavity of the continuation value: only the strict concavity of
        $u$, monotone feasibility, and the fact that the transition
        depends on the choice through savings alone.
        DC-EGM likewise relies on the monotonicity of saving.
        \citet[Theorem~4]{iskhakov2017endogenous} establish the corresponding
        result for each discrete-choice-specific saving function.
    }
\end{theorem}

\begin{lemma}[saving bands]
    \label{lemma: saving bands}
    Under \Cref{asmp: pa class}, fix $t\in\{2,\dots,T\}$ and assign to each
    candidate at $t-1$ a \emph{saving band}: $\{0\}$ to the consume-all
    segment, $\{\bar a\}$ to the corner candidate at a kink $\bar a$, and
    \[
        S_{k,i}:=\big\{a\in\operatorname{int}A_i:\
        R_ia+y_i\in\operatorname{int}\dom(c^{\star k}_t)\big\}
    \]
    to the child of $c^{\star k}_t$ along branch $i$.  The saving
    $x-c(x)$ of each candidate lies in its band at every interior point of
    its domain, and the bands of distinct candidates are disjoint.
\end{lemma}

Disjoint points and open intervals of the real line are totally ordered.
We say that candidate $p$ precedes $q$ in \emph{increasing saving order}
if the band of $p$ lies to the left of the band of $q$; then
$x-p(x)<x-q(x)$ at every interior point of their common domain.  The
consume-all segment comes first; the remaining candidates are ordered by the
transition cell that contains their saving, with each kink corner between
the two cells it separates, and within a cell by the position of their
parent in $\mathbf c_t$.

\begin{corollary}[No switching back]
    \label{corollary: no way back}
    Under \Cref{asmp: pa class}, as wealth increases, once the optimal policy
    switches from one policy child or corner candidate to another, it never
    returns to the former.
\end{corollary}

\begin{proof}
    \label{proof: no way back}
    By \Cref{thm: nondecreasing a} the selected saving is nondecreasing in
    wealth, and by \Cref{lemma: saving bands} it lies in the band of the
    selected candidate.  Since the bands are disjoint, the selected
    candidates follow increasing saving order and none of them recurs.
\end{proof}

The next property is inherited from the terminal period, and it is the
reason why the parent policy carries all the information about marginal
continuation values that the descendant operator needs.

\begin{lemma}[envelope property]
    \label{lemma: envelope}
    Under \Cref{asmp: pa class}, for every $t\in\{1,\dots,T\}$ the policy
    function never jumps up, $c_t^\star(x+)\leq c_t^\star(x-)$, and the
    value function $v_t$ is continuous on $\R_{++}$ with one-sided derivatives
    $v_t'(x\pm)=u'\big(c_t^\star(x\pm)\big)$ at every $x>0$.
\end{lemma}

At $t=T$, \Cref{lemma: envelope} is \Cref{asmp: pa class}(iv); for $t<T$
it is proved jointly with \Cref{thm: policy child,thm: ptd exact} by
backward induction.  Thus the value function has only upward kinks,
located at the downward jumps of consumption.

\begin{lemma}[single crossing]
    \label{lemma: single crossing}
    Under \Cref{asmp: pa class}, let $t\in\{2,\dots,T\}$ and let $p$ precede
    $q$ in increasing saving order among the candidates at $t-1$.  Then
    $v_p'=u'\circ p$ and $v_q'=u'\circ q$ on the interiors of their
    domains, and $\Delta:=v_p-v_q$ is strictly decreasing on the interior
    of their common domain.
\end{lemma}

Two value segments therefore intersect at most once, and the candidate
that saves more is better to the right of the intersection.  At finite or
infinite endpoints, value differences are interpreted as inward limits
whenever direct evaluation is undefined; at $+\infty$ the limit exists
because $\Delta$ is monotone.

Single crossing turns the fusion operator into a one-dimensional sweep,
summarized in \Cref{alg: F}.  The finite domain endpoints of all candidates
split $\R_{++}$ into cells.  Inside a cell every candidate is defined either
throughout or not at all, so a candidate processed later in increasing
saving order can only take over a right-hand part of the cell.  The upper
envelope on a cell is therefore built with a stack: each new candidate is
compared with the rightmost piece of the envelope by evaluating $\Delta$ at
the two ends of that piece, which either discards the new candidate,
removes the piece, or locates a single switching point by Brent's method
\citep[Section~9.3]{press2007numerical}.  Concatenating the cells and merging
adjacent pieces of the same affine policy gives the policy collection.  Each
candidate enters and leaves the stack at most once per cell, so $n$
candidates require $O(n^2)$ evaluations and root-finding problems.
\Cref{alg: F} constructs the value upper envelope used by
\citet{iskhakov2017endogenous} without a grid.
\Cref{app: multibranch example} illustrates fusion with multiple
positive-slope transition branches and compares the resulting policies
with independent direct optimization.

\begin{algorithm}[htbp]
    \caption{Fusion operator $F$}
    \label{alg: F}
    \SetKwInOut{Input}{Input}
    \SetKwInOut{Output}{Output}
    \Input{policy children $Q$ and corner candidates $K$;
        continuation value $v_{t+1}$; relative tolerance $\varepsilon_{\mathrm{rel}}>0$;}
    \Output{policy collection $\mathbf c_t$;}
    $(q_0,\ldots,q_n)\gets Q\cup K$ in increasing saving order\tcp*{\Cref{lemma: saving bands}}
    $0=e_0<e_1<\cdots<e_{m+1}=+\infty\gets$ the distinct domain endpoints of $q_0,\ldots,q_n$\;
    $\mathbf c_t\gets[\,]$\;
    \For{$k=0,\ldots,m$}{
        $E\gets[\,]$\tcp*{upper envelope on the cell $[e_k,e_{k+1}]$}
        \For{each $q_j$ defined on $[e_k,e_{k+1}]$, in increasing saving order}{
            \While{$E\neq[\,]$}{
                $p\gets$ last segment of $E$, with domain $[L,R]$\;
                Define $\Delta(x)\gets v_p(x)-v_{q_j}(x)$ using
                \eqref{eq: value segment}\tcp*{strictly decreasing}
                \uIf{$\Delta(R)\geq0$}{
                    \textbf{break}\tcp*{$q_j$ is not better on $[L,R]$}
                }
                \uElseIf{$\Delta(L)\leq0$}{
                    remove $p$ from $E$\tcp*{$q_j$ is better on $[L,R]$}
                }
                \Else{
                    find $\xi\in(L,R)$ with $\Delta(\xi)=0$ by Brent's method
                    with tolerance $\varepsilon_{\mathrm{rel}}$\;
                    restrict $p$ to $[L,\xi]$; \textbf{break}\;
                }
            }
            $\ell\gets$ right endpoint of the last segment of $E$, or $e_k$ if $E=[\,]$\;
            \If{$\ell<e_{k+1}$}{append $q_j$ restricted to $[\ell,e_{k+1}]$ to $E$\;}
        }
        append $E$ to $\mathbf c_t$\;
    }
    Merge adjacent segments of $\mathbf c_t$ with identical coefficients\;
    \Return{$\mathbf c_t$}\;
\end{algorithm}

\FloatBarrier
The PTD algorithm constructs the policy tree by alternately applying the
descendant operator $M$ and the fusion operator $F$, as summarized in
\Cref{alg: deterministic ptd}.

\begin{algorithm}[H]
    \caption{PTD algorithm for deterministic models}
    \label{alg: deterministic ptd}
    \SetKwInOut{Input}{Input}
    \SetKwInOut{Output}{Output}
    \Input{a model in \Cref{asmp: pa class}; terminal policy collection
        and payoff $v_T$; relative tolerance $\varepsilon_{\mathrm{rel}}>0$;}
    \Output{policy collections $(\mathbf c_1,\ldots,\mathbf c_T)$;}
    $\mathbf c_T\gets$ terminal policy collection\tcp*{consume all in the illustration model}
    \For{$t=T-1,T-2,\ldots,1$}{
        $Q\gets[\,]$\tcp*{policy children}
        \For{each $p\in\mathbf c_{t+1}$ and each positive-slope branch $i$ of $f_t$}{
            $q\gets M(p,i)$\tcp*{\Cref{alg: M}}
            \If{$q\neq\emptyset$}{append $q$ to $Q$\;}
        }
        $K\gets$ feasible corner candidates\tcp*{\Cref{thm: policy child}}
        $\mathbf c_t\gets F(Q,K;v_{t+1},\varepsilon_{\mathrm{rel}})$\tcp*{\Cref{alg: F}}
        Recover $v_t$ using \eqref{eq: path terminal value}\;
    }
    \Return{$(\mathbf c_1,\ldots,\mathbf c_T)$}\;
\end{algorithm}

Now we consider the size of the policy collections that the PTD algorithm constructs.
With at most $B$ positive-slope transition branches and $K$ corner
candidates that can be optimal per period, each parent generates at most $B$ children.
By \Cref{corollary: no way back}, each selected candidate occupies at most
one interval, so
\begin{equation}
    \label{eq: policy collection bound}
    |\mathbf{c}_{t-1}| \leqslant B\,|\mathbf{c}_t| + K.
\end{equation}
In the illustration model, $B=K=1$ and a single terminal segment imply
$|\mathbf{c}_t|\leqslant T-t+1$.
With $B\geqslant2$ the bound grows geometrically,
$|\mathbf c_1|\leqslant B^{T-1}|\mathbf c_T|+K(B^{T-1}-1)/(B-1)$, although
fusion typically discards most dominated children.

\begin{theorem}[exactness of PTD]
    \label{thm: ptd exact}
    Under \Cref{asmp: pa class}, for every $t \in \{1, \dots, T\}$ the
    optimal policy function $c^{\star}_{t}$ is piecewise affine with
    finitely many segments, and the policy collection $\mathbf{c}_t$ of
    \Cref{def: policy collection} exists and is unique under the save-more
    tie rule.  \Cref{alg: deterministic ptd}
    computes the affine coefficients in closed form and locates every kink
    and switching point to any prescribed positive root-finding tolerance
    in finitely many operations.
\end{theorem}

\begin{remark}
    \Cref{thm: ptd exact} is stated in exact arithmetic: the affine
    coefficients are exact, and the root-finding tolerance applies to each
    switching point given the computed collection of the following period.
    On the last, unbounded cell \Cref{alg: F} needs the sign of
    $\lim_{x\to\infty}\Delta(x)$.  Our implementation instead brackets the
    switching point by doubling up to a finite wealth level of $10^{16}$;
    if no switching point is found below it, the solver stops with an
    error rather than extrapolating the comparison; this did not occur in any
    of our experiments.
\end{remark}

\subsection{Performance of PTD solver for the deterministic model}
\label{subsec: deterministic performance}

Now we show the accuracy and speed of the PTD algorithm by solving the
deterministic dynamic optimization problem \eqref{deterministic bellman} and comparing it
with DC-EGM.  To the best of our knowledge, DC-EGM is among the most
accurate and efficient methods for solving non-convex dynamic programming
problems.  We refer readers to \citet{iskhakov2017endogenous}
for the details of DC-EGM.
Since both methods
construct the policy from the same Euler equation, the Euler-equation
residual used in \citet{iskhakov2017endogenous} cannot discriminate
between them.
Instead, we measure accuracy directly by value and run a
``utility contest'': every agent follows each computed policy through
all 50 periods to obtain a realized consumption path
$\{c_t^{(m)}\}_{t=1}^{T}$ for each method $m$, with realized discounted
utility $v_m=\sum_{t=1}^{T}\beta^{t-1}u(c_t^{(m)})$.
A method $m$ is a strict winner if every other method's value is
strictly below $v_m-\tau$, where $\tau$ is the numerical tolerance.\footnote{
At each draw, we set
\[
    \tau=64\,\epsilon_{\mathrm{mach}}\,
    \max\left\{1,\max_m\sum_{t=1}^{T}
    \left|\beta^{t-1}u(c_t^{(m)})\right|\right\},
\]
where $\epsilon_{\mathrm{mach}}=2^{-52}$ is
double-precision machine epsilon.
}
If several methods have values within $\tau$ of the highest value,
they record a shared tie.
Because risk aversion varies across agents, we measure accuracy
losses by the consumption-equivalent gap relative to PTD.\footnote{
    For each draw, we scale PTD consumption by the same factor $\lambda$ in
    every period until the scaled PTD path gives the same utility as the
    method being evaluated.  The reported shortfall is $100\max\{1-\lambda,0\}$ percent;
    for example, $\lambda=0.95$ means that
    the method is equivalent to reducing
    PTD consumption by 5 percent in every period.
}

The contest gives 10,000 agents randomized preferences and initial
wealth: a Latin-hypercube sample of the discount factor $\beta$,
the relative risk aversion coefficient $\gamma$,
and the initial wealth $x_1$ on
$[0.90,0.995]\times[0.5,5]\times[3,50]$,
with the remaining parameters fixed at $T=50$, $R=1.1$, $\underline{x}=3$
and $y_t=1$ for all $t\in\{2,\dots,T\}$, as in
\Cref{subsec: main ideas for deterministic solver}.
PTD is grid-free, whereas DC-EGM requires an exogenous end-of-period asset
$a$ grid; we use 100 points on $[0,50]$, 200 points on $[0,100]$, and 400 points
on $[0,100]$, denoted DC-EGM1, DC-EGM2, and DC-EGM3, respectively.
DC-EGM4 uses 400 nodes equally spaced in $\log(1+a)$ on
$[0,10{,}000]$, retaining DC-EGM3's node count while expanding the
domain and concentrating nodes near zero.\footnote{
    Our Julia implementation of DC-EGM is adapted from Fedor Iskhakov's
    MATLAB code (\url{https://github.com/fediskhakov/dcegm}) and
    Florian Oswald's Julia package
    (\url{https://github.com/floswald/DCEGM.jl}).
}

The experiments were run with Julia 1.12.7 on a laptop with an Intel Core
Ultra 9 275HX CPU. Accuracy is evaluated over all 10,000 draws.\footnote{
    We use 24 Julia threads for all deterministic and stochastic accuracy
    experiments, while speed comparisons use one Julia thread
    and one BLAS thread.
}
For timing, all five methods use the same seeded subset
of 1,000 draws from this sample, with one Julia thread and one BLAS thread.
Each measurement includes fresh policy construction and simulation of one
50-period path; compilation warmup is excluded. We report the mean and
median elapsed time across these draws.
PTD locates every switching point by Brent's method with relative
tolerance $\varepsilon_{\mathrm{rel}}=10^{-12}$.

\Cref{tab: deterministic performance} reports the results. PTD wins
strictly at 656 draws and shares the highest utility within the numerical
tolerance at 9,343 draws. The remaining draw is a strict DC-EGM3 win under
this tolerance, with a utility advantage of only $2.15\times10^{-12}$.
The other DC-EGM configurations have no strict wins. Across all draws
and dates, including the terminal date, PTD retains 15.38 policy segments
on average and at most 50.
In both mean and median time, PTD is slightly slower than DC-EGM1 on the
coarsest grid but faster than DC-EGM2 on a finer grid, by a factor of about
1.5, and about five and four times faster than DC-EGM3 and DC-EGM4,
respectively.

\begin{table}[htbp]
    \centering
    \caption{Deterministic PTD and DC-EGM performance}
    \label{tab: deterministic performance}
    {\small\setlength{\tabcolsep}{4pt}
        \begin{tabular}{llrrrrr}
            \toprule
            Method  & Grid of $a$                & Mean time & Median time & Strict wins & Ties & Max. CEG \\
                    &                            & (ms)      & (ms)        &             &      & (\%)     \\
            \midrule
            PTD     & grid free                  & 12.339    & 10.822      & 656         & 9343 & 0.00     \\
            DC-EGM1 & [0,50], 100                & 8.548     & 7.096       & 0           & 8259 & 16.26    \\
            DC-EGM2 & [0,100], 200               & 19.690    & 16.558      & 0           & 8270 & 6.93     \\
            DC-EGM3 & [0,100], 400               & 61.144    & 56.035      & 1           & 9313 & 4.54     \\
            DC-EGM4 & [0,10000], 400 (log space) & 51.248    & 46.893      & 0           & 8418 & 5.70     \\
            \bottomrule
        \end{tabular}
    }
    \fnote{Notes: Times cover a fresh solve and one path on a single thread after warmup,
        using a common 1,000-draw subset. Accuracy uses 10,000 draws.
        Strict wins and ties count the best utilities
        within numerical tolerance; a tie can include several methods.
        Max. CEG is the largest consumption-equivalent gap
        (shortfall relative to PTD),
        in percent.}
\end{table}

\begin{figure}[htbp]
    \centering
    \includegraphics[width=0.9\textwidth]{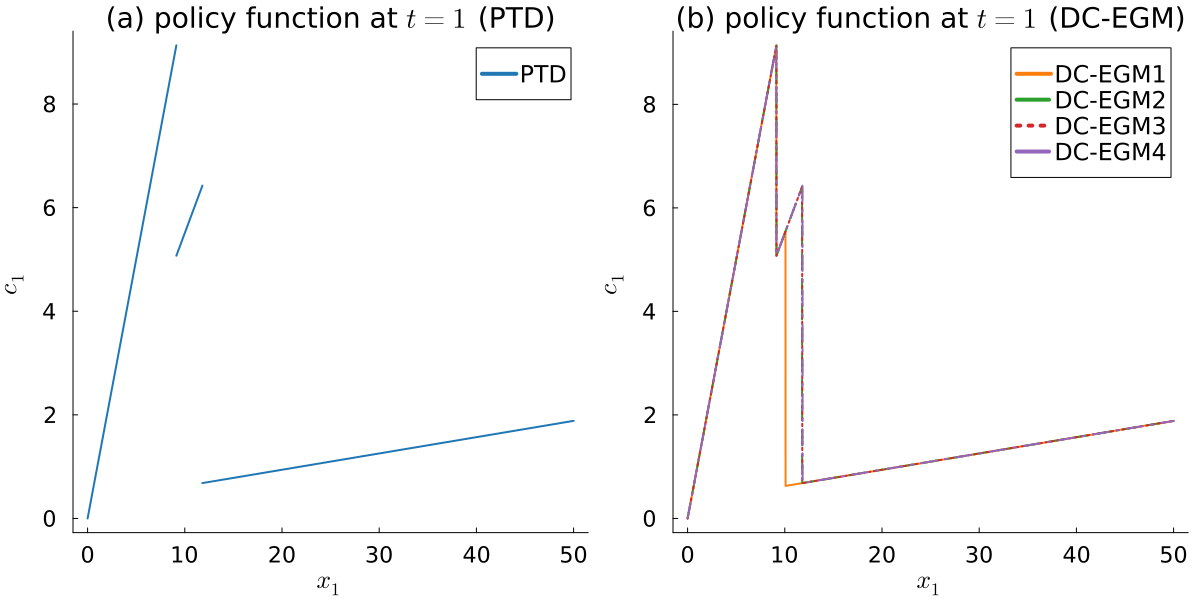}
    \caption{Policy functions derived from PTD and our Julia implementation
        of DC-EGM}
    \label{fig: deterministic policy ptd and egm}
    \fnote{Notes: Period-$1$ policies are shown for $x_1\in[0,50]$, with
        $\beta=0.98$, $\gamma=1$, $R=1.1$, $\underline{x}=3$, $T=50$,
        and $y_t=1$ for $t\in\{2,\ldots,T\}$.
        DC-EGM1 through DC-EGM4 use the four asset grids reported in
        \Cref{tab: deterministic performance}.
    }
\end{figure}

Two numerical mechanisms help explain the DC-EGM losses in this experiment.  First, its value upper
envelope is constructed by interpolating the value correspondence on
grids, so the switch points of the policy are located only up to the
grid resolution: in \Fref{fig: deterministic policy ptd and egm}, the
DC-EGM policies slightly shift the PTD switching points.
Second, when the optimal saving path leaves the asset-grid
domain, the policy is extrapolated, and this extrapolation error
can contribute to the tail losses in \Cref{tab: deterministic performance}.
Both errors can be reduced by expanding, refining, or rearranging the
$a$ grid for each specific parameter setting, as the improvement from
DC-EGM1 to DC-EGM3 shows.
DC-EGM4's larger maximum consumption-equivalent gap than DC-EGM3
($5.70\%$ versus $4.54\%$)
may reflect a trade-off between interpolation and extrapolation error when
the same number of nodes is redistributed over a wider domain.
But the grid-free PTD algorithm is an off-the-shelf method:
it requires no tuning and is essentially never dominated by EGM.

  \section{Policy-Tree Descendant Algorithm for Stochastic Models}
  \label{sec: stochastic ptd}

\subsection{Simulation-based approach}
\label{sec: ce oracle}

After describing the PTD algorithm for the deterministic problem, now
we can tackle the stochastic problem \eqref{eq: stochastic bellman}.
Before entering the details, we first introduce the distinctive feature
of the stochastic PTD methods: they are \emph{simulation-based} solvers.
For algorithms like EGM and VFI, to simulate a consumption--saving path,
we need to solve the policy functions of all periods globally on state
grids first, and then evaluate them along the path.
PTD avoids this process
by simulating the state-policy path starting from the observed state
directly: at every observed state, the agent solves a deterministic
problem anchored there, implements only the current action, observes the
next innovation, and repeats at the newly observed state.

The key ingredients of the stochastic PTD methods are the
certainty-equivalent (CE) value $v^{\mathrm{CE}}$ and policy
$c^{\mathrm{CE}}$ returned by the deterministic PTD solver: we use the
CE value to approximate the maximand
$u(c_t)+\beta\,\mathbb E\big[V_{t+1}(X_{t+1},S_{t+1})
  \,\big|\,S_t=s_t\big]$ of the
Bellman equation \eqref{eq: stochastic bellman}.

At an observed date-$t$ state $s$,
define the nominal future income sequence
\begin{equation}
  \overline y_{\tau\mid t}(s)
  :=\mathbb E[Y_\tau\mid S_t=s],
  \qquad \tau=t+1,\ldots,T.
  \label{eq: nominal income path}
\end{equation}
Fix the complete vector
$\overline{\mathbf y}_{t+1:T\mid t}(s) :=
  [\overline y_{t+1\mid t}(s), \overline y_{t+2\mid t}(s), \ldots,
  \overline y_{T\mid t}(s)]$
and
solve the deterministic problem \eqref{deterministic bellman} from date
$t$ through $T$ with this income sequence.
The \emph{CE value}
$v^{\mathrm{CE}}_{\tau\mid t}(x;s)$ is the deterministic value function
$v_\tau$ on this CE path, and the \emph{CE policy}
$c^{\mathrm{CE}}_{\tau\mid t}(x;s)$ is the corresponding
optimal policy; the subscript $\tau \mid t$ makes
the anchoring date $t$ explicit.\footnote{A similar approach is used in the case of stochastic returns, where the CE path is defined by the conditional mean of the return process.}

We propose two ways to use the CE value to approximate the maximand of
the Bellman equation \eqref{eq: stochastic bellman}.  Following the
simulated certainty-equivalent approximation (SCEQ) method
of \citet{cai2023sceq}, we can
directly use the CE value to approximate the whole maximand, so that
the current action is simply the CE policy at the observed state; this
leads to PTD-SCEQ in \Cref{sec: ptd sceq}.  Alternatively, we can borrow
the idea of one-step rollout from \citet{bertsekas2025course}: keep
the expectation over the next innovation and use the CE value as the
approximation of the next-period value; this leads to PTD-OSA in
\Cref{sec: ptd osa}.
Other simulation-based stochastic extensions of the deterministic PTD solver are also possible.


\subsection{PTD-SCEQ}
\label{sec: ptd sceq}

The SCEQ method of
\citet{cai2023sceq} repeatedly solves a deterministic model on the CE
path anchored at the state actually reached, implements its current
action, and then advances the system with a stochastic innovation.
We implement their algorithm with the deterministic PTD solver, defined formally as \Cref{alg: ptd sceq}.

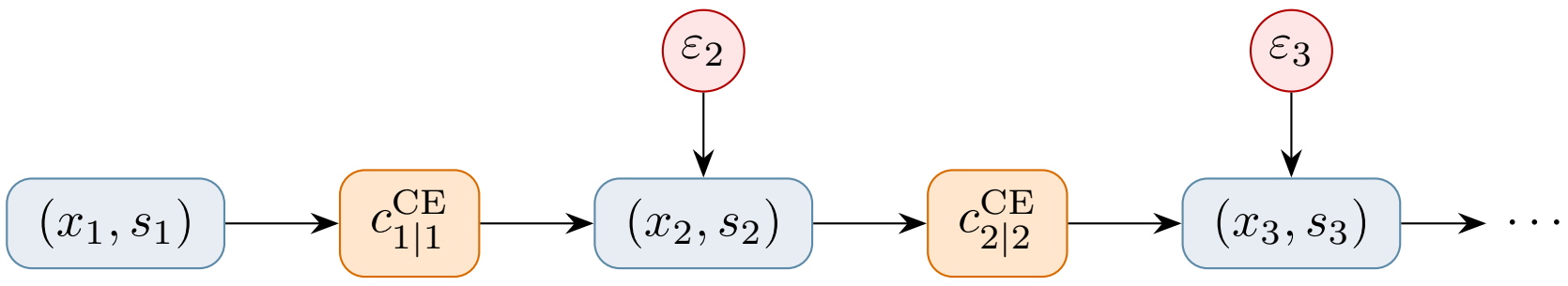
\begin{figure}[htbp]
  \centering
  \begin{tikzpicture}[
        >={Stealth[length=2mm]},
        font=\small,
        state/.style={draw=airforceblue, fill=airforceblue!15,
                rounded corners=5pt, inner xsep=6pt, inner ysep=4pt},
        action/.style={draw=orange!85!black, fill=orange!20,
                rounded corners=5pt, inner xsep=6pt, inner ysep=4pt},
        shock/.style={draw=red!70!black, fill=red!10, circle,
                inner sep=2pt},
    ]
    \node[state] (x1) {$(x_1,s_1)$};
    \node[action, right=8mm of x1] (c1) {$c^{\mathrm{CE}}_{1\mid1}$};
    \node[state, right=8mm of c1] (x2) {$(x_2,s_2)$};
    \node[action, right=8mm of x2] (c2) {$c^{\mathrm{CE}}_{2\mid2}$};
    \node[state, right=8mm of c2] (x3) {$(x_3,s_3)$};
    \node[right=6mm of x3] (more) {$\cdots$};
    \node[shock, above=6mm of x2] (e2) {$\varepsilon_2$};
    \node[shock, above=6mm of x3] (e3) {$\varepsilon_3$};
    \draw[->] (x1) -- (c1);
    \draw[->] (c1) -- (x2);
    \draw[->] (e2) -- (x2);
    \draw[->] (x2) -- (c2);
    \draw[->] (c2) -- (x3);
    \draw[->] (e3) -- (x3);
    \draw[->] (x3) -- (more);
\end{tikzpicture}
  \caption{Simulated path of PTD-SCEQ}
  \label{fig: ptd sceq idea}
  \fnote{Notes: Blue rounded boxes are observed states, orange
    rounded boxes are implemented actions, and red circles are
    realized innovations.  Each action is the first action of the
    CE problem re-solved at the current observed state.}
\end{figure}

\Fref{fig: ptd sceq idea} illustrates a simulated path of PTD-SCEQ:
at each observed state, the agent implements the first optimal action
of the CE problem anchored there, and the realized innovation moves
her to the next observed state, where she re-solves a new CE problem.

\begin{algorithm}[htbp]
    \caption{PTD-SCEQ}
    \label{alg: ptd sceq}
    \SetKwInOut{Input}{Input}
    \SetKwInOut{Output}{Output}
    \Input{initial observed state $(x_1, s_1)$; innovation sequence
        $\{\ve_t\}_{t=2}^{T}$;
        parameters of \eqref{eq: stochastic bellman};}
    \Output{simulated path $\{(x_t, s_t, c_t)\}_{t=1}^{T}$;}

    \For{$t=1,2,\ldots,T-1$}{
        construct the nominal income vector
        $\overline{\mathbf y}_{t+1:T\mid t}(s_t)$ by
        \eqref{eq: nominal income path}\;
        solve the deterministic problem \eqref{deterministic bellman}
        on this path using \Cref{alg: deterministic ptd}\;
        $c_t \gets c^{\mathrm{CE}}_{t\mid t}(x_t;s_t)$
        \tcp*{implement only the first action}
        observe the innovation $\varepsilon_{t+1}$\;
        $(x_{t+1}, s_{t+1}) \gets$ true transition
        \eqref{eq: true transition}\;
    }
    $c_T \gets c_T^\star(x_T,s_T)$\tcp*{apply the terminal policy}
    \Return{$\{(x_t, s_t, c_t)\}_{t=1}^{T}$}\;
\end{algorithm}

PTD-SCEQ avoids stochastic branching: every decision invokes one
deterministic policy-tree solve.  This feature makes it extremely
fast, but it also brings a limitation: conditional-mean substitution
discards precautionary saving, so the method may lose accuracy when
the income process is highly volatile or
the risk aversion coefficient $\gamma$ is large.


\subsection{PTD-OSA}
\label{sec: ptd osa}

Unlike PTD-SCEQ, which replaces all random variables with their conditional means, PTD-OSA (\Cref{alg: ptd osa})---where OSA denotes \emph{one-step-ahead}---instead retains the distribution of the next innovation and uses the CE
values as continuation values from the next period on, following the
one-step rollout idea of \citet{bertsekas2025course}.  At an observed
state $(x_t,s_t)=(x,s)$, we approximate the expectation in the maximand of
\eqref{eq: stochastic bellman} using
Gauss--Hermite nodes $\{\varepsilon_{t+1}^j\}_{j=1}^{J}$ with weights
$\{w_j\}_{j=1}^{J}$ and choose consumption to maximize the approximate
action value $\widehat Q_t^{\mathrm{OSA}}$:
\begin{equation}
  \widehat Q_t^{\mathrm{OSA}}(c;x,s)
  =u(c)+\beta\sum_{j=1}^{J}w_j
  v^{\mathrm{CE}}_{t+1\mid t+1}
  \big(x_{t+1}^j;s_{t+1}^j\big),
  \qquad 0\leqslant c\leqslant x,
  \label{eq: osa objective}
\end{equation}
where the quantities associated with node $j$ are
$s_{t+1}^j=g_t(s,\varepsilon_{t+1}^j)$,
$y_{t+1}^j=h_{t+1}(s_{t+1}^j)$, and
$x_{t+1}^j=\max\{R(x-c)+y_{t+1}^j,\underline{x}\}$.
The same $c$ appears in every summand of \eqref{eq: osa objective}: it is
the date-$t$ action chosen under uncertainty between the current and next periods only.

\begin{figure}[htbp]
  \centering
  \resizebox{\textwidth}{!}{%
    \begin{tikzpicture}[
        >={Stealth[length=2mm]},
        font=\small,
        state/.style={draw=airforceblue, fill=airforceblue!15,
                rounded corners=5pt, inner xsep=6pt, inner ysep=4pt},
        action/.style={draw=orange!85!black, fill=orange!20,
                rounded corners=5pt, inner xsep=6pt, inner ysep=4pt},
        value/.style={draw=teal!70!black, fill=teal!12,
                rounded corners=5pt, inner xsep=5pt, inner ysep=3pt},
        shock/.style={draw=red!70!black, fill=red!10, circle,
                inner sep=2pt},
    ]
    \node[state] (x1) {$(x_1,s_1)$};
    \node[value, above right=6mm and 12mm of x1] (v21)
    {$v^{\mathrm{CE}}_{2\mid2}(\,\cdot\,;s^{1}_{2})$};
    \node[value, below right=6mm and 12mm of x1] (v2Q)
    {$v^{\mathrm{CE}}_{2\mid2}(\,\cdot\,;s^{J}_{2})$};
    \path (v21) -- (v2Q) node[midway] {$\vdots$};
    \node[action] (c1) at
    ($(v21.east)!0.5!(v2Q.east)+(11mm,0)$)
    {$c^{\mathrm{OSA}}_{1}$};
    \node[state, right=8mm of c1] (x2) {$(x_2,s_2)$};
    \node[shock, above=9mm of x2] (e2) {$\varepsilon_2$};
    \node[value, above right=6mm and 12mm of x2] (v31)
    {$v^{\mathrm{CE}}_{3\mid3}(\,\cdot\,;s^{1}_{3})$};
    \node[value, below right=6mm and 12mm of x2] (v3Q)
    {$v^{\mathrm{CE}}_{3\mid3}(\,\cdot\,;s^{J}_{3})$};
    \path (v31) -- (v3Q) node[midway] {$\vdots$};
    \node[action] (c2) at
    ($(v31.east)!0.5!(v3Q.east)+(11mm,0)$)
    {$c^{\mathrm{OSA}}_{2}$};
    \node[state, right=8mm of c2] (x3) {$(x_3,s_3)$};
    \node[shock, above=9mm of x3] (e3) {$\varepsilon_3$};
    \node[right=11mm of x3] (more) {$\cdots$};
    \draw[->] (x1) --
    node[above, sloped] {$\varepsilon^{1}_{2}$} (v21);
    \draw[->] (x1) --
    node[below, sloped] {$\varepsilon^{J}_{2}$} (v2Q);
    \draw[->] (v21.east) -- (c1);
    \draw[->] (v2Q.east) -- (c1);
    \draw[->] (c1) -- (x2);
    \draw[->] (e2) -- (x2);
    \draw[->] (x2) --
    node[above, sloped] {$\varepsilon^{1}_{3}$} (v31);
    \draw[->] (x2) --
    node[below, sloped] {$\varepsilon^{J}_{3}$} (v3Q);
    \draw[->] (v31.east) -- (c2);
    \draw[->] (v3Q.east) -- (c2);
    \draw[->] (c2) -- (x3);
    \draw[->] (e3) -- (x3);
    \draw[->, dashed] (x3.east) -- ++(10mm, 7mm);
    \draw[->, dashed] (x3.east) -- ++(10mm, -7mm);
\end{tikzpicture}%
  }
  \caption{Simulated path of PTD-OSA}
  \label{fig: ptd osa idea}
  \fnote{Notes: Blue rounded boxes denote observed states, teal rounded
    boxes denote the CE values at the next-period states associated
    with the quadrature nodes, orange rounded boxes denote implemented
    actions, and red circles denote realized innovations.  At each
    observed state, the action
    maximizes the approximate action value
    \eqref{eq: osa objective}; the dashed arrows indicate that the
    construction repeats at $(x_3,s_3)$.}
\end{figure}
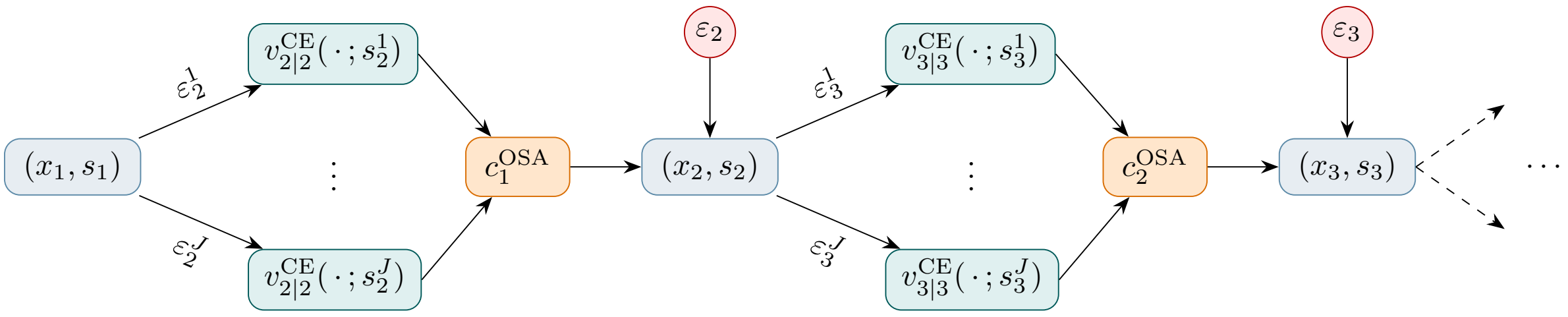

\Fref{fig: ptd osa idea} illustrates a simulated PTD-OSA path up to $t=3$.
At each observed state, the agent considers the quadrature nodes for the
next innovation, uses the CE values at the corresponding next-period
states as continuation values, and implements the maximizer of
\eqref{eq: osa objective}.

\begin{algorithm}[htbp]
    \caption{PTD-OSA}
    \label{alg: ptd osa}
    \SetKwInOut{Input}{Input}
    \SetKwInOut{Output}{Output}
    \Input{initial observed state $(x_1, s_1)$; innovation sequence
    $\{\ve_t\}_{t=2}^{T}$; quadrature nodes and weights
    $\{(\varepsilon^j, w_j)\}_{j=1}^{J}$;
    parameters of \eqref{eq: stochastic bellman};}
    \Output{simulated path $\{(x_t, s_t, c_t)\}_{t=1}^{T}$;}

    \For{$t=1,2,\ldots,T-1$}{
    $s_{t+1}^j \gets g_t(s_t, \varepsilon^j)$ for
    $j = 1, \ldots, J$\;
    $y_{t+1}^j \gets h_{t+1}(s_{t+1}^j)$ for
    $j = 1, \ldots, J$\;
    build the CE value
    $v^{\mathrm{CE}}_{t+1\mid t+1}(\,\cdot\,;s^j_{t+1})$ at every
    node using \Cref{alg: deterministic ptd}\;
    arrange brackets over $(0,x_t)$ such that every floor
    indicator and every CE-policy segment in \eqref{eq: osa euler}
    is unchanged within each bracket
    \tcp*{endpoints: transfer boundaries and CE-policy segment boundaries}
    $\mathcal C_t\gets\{x_t\}\cup\{\text{bracket endpoints}\}$
    \tcp*{consume-all and boundary candidates}
    add to $\mathcal C_t$ the unique root (\Cref{prop: osa euler}) of \eqref{eq: osa euler}
    in every bracket whose Euler residual changes sign
    \tcp*{Brent's method; relative tolerance $10^{-12}$}
    $c_t\gets$ a maximizer of
    $\widehat Q_t^{\mathrm{OSA}}(c;x_t,s_t)$ over $c\in\mathcal C_t$
    \tcp*{choose smaller $c$ in a tie}
    observe the innovation $\varepsilon_{t+1}$\;
    $(x_{t+1}, s_{t+1}) \gets$ true transition
    \eqref{eq: true transition}\;
    }
    $c_T \gets c_T^\star(x_T,s_T)$\tcp*{apply the terminal policy}
    \Return{$\{(x_t, s_t, c_t)\}_{t=1}^{T}$}\;
\end{algorithm}

\begin{proposition}
  \label{prop: osa euler}
Under \Cref{asmp: pa class} with $u'(0+)=+\infty$, every interior maximizer $c_t^{\mathrm{int}}\in(0,x)$
of \eqref{eq: osa objective} satisfies the quadrature Euler equation
\begin{equation}
  u'(c_t^{\mathrm{int}})
  =\beta R\sum_{j=1}^{J}w_j\,
  \mathbb 1\big\{R(x-c_t^{\mathrm{int}})
  +y_{t+1}^j>\underline{x}\big\}\,
  u'\Big(c^{\mathrm{CE}}_{t+1\mid t+1}
  \big(x_{t+1}^j;s_{t+1}^j\big)\Big).
  \label{eq: osa euler}
\end{equation}
On any interval of $c$ on which every floor indicator and every CE-policy
segment in \eqref{eq: osa euler} are fixed, the equation has at most one
root.  Hence every maximizer of \eqref{eq: osa objective} is $c=x$, an
endpoint of such an interval, or such a root.
\end{proposition}

Thus, we only need to solve the Euler equation \eqref{eq: osa euler},
which may
admit several solutions because the floor indicators switch, but at
most one within each bracket of \Cref{alg: ptd osa}.
Then we
compare the interior solutions and the transfer-boundary candidates
with the option of consuming all the wealth.
PTD-OSA incorporates one period of income risk
into the current decision,
thereby partially restoring precautionary saving at the cost of solving
up to $J$ CE problems per decision; when income is i.i.d., the CE problems coincide across nodes and their plans can be cached.


\subsection{Performance of PTD solver for the stochastic model}
\label{sec: stochastic performance}

Now we examine the performance of the stochastic PTD methods in the
three examples of \Cref{sec: model}.  The contenders include the standard DC-EGM for one choice and one state variable; we also use the grid operations from the G2EGM algorithm of \citet{druedahl2017general} for the examples with additional exogenous state variables.\footnote{
  Our Julia implementation of G2EGM is adapted from Jeppe Druedahl's
  C++ code (\url{https://github.com/JeppeDruedahl/G2EGM}).
}  All exercises keep $T=50$, $R=1.10$, and $\underline{x}=3$.
We again measure accuracy directly by value: recalling
\eqref{eq: policy welfare}, a policy $\pi$ is evaluated by
its expected discounted utility from the initial state,
\begin{equation*}
  V_1^\pi(x_1,s_1)
  =\mathbb E^\pi\!\left[
    \left.\sum_{t=1}^{T}\beta^{t-1}u(C_t)\,\right|\,
    X_1=x_1,S_1=s_1
    \right],
\end{equation*}
which we estimate by averaging realized discounted utilities over
common hidden shock paths.

\subsubsection{Example 1, i.i.d.}

The i.i.d. contest compares PTD-SCEQ, PTD-OSA, and DC-EGM across 100
randomized configurations: a fixed-seed Latin-hypercube sample of the
discount factor $\beta$, the relative risk aversion coefficient
$\gamma$, and the initial wealth $x_1$ on
$[0.90,0.995]\times[0.5,5]\times[3,50]$.  Every configuration is run
in two variance panels of \eqref{eq: i.i.d. lognormal},
$\sigma\in\{0.1,0.5\}$.  Within a
configuration, the three methods face the same 100 hidden income
paths, which are used for the Monte Carlo integration of the expected
utility in \eqref{eq: policy welfare}.  DC-EGM uses 6,401
log-spaced end-of-period asset points on $[0,60{,}000]$: the wide
asset range reduces the need for extrapolation at high wealth,
while the log spacing keeps the
grid dense in the low-asset region where the floor-induced kinks lie.
PTD-OSA and DC-EGM share the same five-node
Gauss--Hermite rule.
Every method solved all 100 configurations in both panels, and all 100
configurations of the AR(1) contest below, without failures or
replacements.
For timing, we simulate one path for each agent on a single thread.

\Cref{tab: i.i.d. contest outcomes} reports the winning shares and the
mean and median single-path times.
For single-path simulation, PTD-SCEQ is over 100 times faster than
DC-EGM in median runtime, while PTD-OSA is about 60 times faster.
However, DC-EGM can amortize its policy-construction cost across many
paths for an agent with fixed preferences and may
become faster for such workloads.

In \Cref{tab: i.i.d. contest outcomes},
a point win means that a method attains the strictly highest
estimated expected welfare in a contest.
A resolved win means that the method's paired
95 percent Monte Carlo intervals for the utility differences are favorable
against both alternatives.

PTD-OSA has the largest point-win share in both panels: 52 percent
at baseline and 42 percent at higher variance.
PTD-SCEQ has more point wins than DC-EGM at low variance but fewer at
high variance, consistent with its omission of the precautionary saving
motive.

\begin{table}[H]
  \centering
  \caption{i.i.d. contest outcomes and single-path elapsed time}
  \label{tab: i.i.d. contest outcomes}
\begin{tabular}{lrrrr}
\toprule
Method & \makecell{Point win\\(\%)} & \makecell{Resolved win\\(\%)} & \makecell{Mean time\\(s)} & \makecell{Median time\\(s)} \\
\midrule
\multicolumn{5}{l}{Baseline ($\sigma=0.1$)} \\
PTD-SCEQ & 29 & 3 & 0.219 & 0.209 \\
PTD-OSA & 52 & 4 & 0.437 & 0.363 \\
DC-EGM & 9 & 0 & 21.281 & 21.057 \\
\midrule
\multicolumn{5}{l}{Higher variance ($\sigma=0.5$)} \\
PTD-SCEQ & 13 & 0 & 0.216 & 0.213 \\
PTD-OSA & 42 & 3 & 0.435 & 0.359 \\
DC-EGM & 34 & 6 & 21.846 & 21.679 \\
\bottomrule
\end{tabular}

  \fnote{Notes: Times cover a fresh solve and one path on a single thread
    after warmup, using 100 agents per panel. Point wins denote the
    strictly highest estimated expected utility. Resolved wins require
    favorable paired 95\% utility-difference intervals against both
    alternatives.}
\end{table}

The pairwise comparisons in \Cref{tab:iid-ce-gaps} provide additional
detail. Here, consumption-equivalent gaps are signed,
with positive values favoring the
first-named method.
At baseline, PTD-SCEQ and PTD-OSA have resolved pairwise wins
over DC-EGM in 58 and 63 percent of configurations, respectively.
At higher variance, these shares fall to 27 and 30 percent.
In this panel, PTD-SCEQ's
5th-percentile consumption-equivalent gap relative to DC-EGM is approximately $-0.032\%$.
PTD-OSA's corresponding 5th-percentile consumption-equivalent gap is
approximately $-0.012\%$, consistent
with its capturing only part of the precautionary saving motive.

\begin{table}[H]
  \singlespacing
  \centering
  \caption{i.i.d. pairwise consumption-equivalent gaps (CEGs) and resolution}
  \label{tab:iid-ce-gaps}
  {\small\setlength{\tabcolsep}{4pt}
\begin{tabular}{llrrrrrr}
\toprule
 & & \multicolumn{3}{c}{CEG (basis points)} & \multicolumn{3}{c}{Pairwise resolution (\%)} \\
\cmidrule(lr){3-5}\cmidrule(lr){6-8}
Method A & Method B & P5 & Median & P95 & A resolved & B resolved & Unresolved \\
\midrule
\multicolumn{8}{l}{Baseline ($\sigma=0.1$)} \\
PTD-SCEQ & PTD-OSA & -0.002 & -0.000 & 0.000 & 3.00 & 8.00 & 89.00 \\
PTD-SCEQ & DC-EGM & -0.002 & 0.115 & 0.476 & 58.00 & 0.00 & 42.00 \\
PTD-OSA & DC-EGM & -0.000 & 0.118 & 0.476 & 63.00 & 0.00 & 37.00 \\
\midrule
\multicolumn{8}{l}{Higher variance ($\sigma=0.5$)} \\
PTD-SCEQ & PTD-OSA & -2.512 & -0.026 & 0.006 & 0.00 & 28.00 & 72.00 \\
PTD-SCEQ & DC-EGM & -3.199 & 0.000 & 0.514 & 27.00 & 17.00 & 56.00 \\
PTD-OSA & DC-EGM & -1.235 & 0.002 & 0.510 & 30.00 & 7.00 & 63.00 \\
\bottomrule
\end{tabular}
\fnote{Notes: CEG is the consumption-equivalent gap; positive values favor method A. One basis point equals 0.01\%. A or B is resolved when its paired 95\% utility-difference interval favors that method.}
}
\end{table}

\subsubsection{Example 2, AR(1)}

The AR(1) contest keeps the persistent income process
\eqref{eq: scalar ar1} with $\rho=0.9$, $\sigma_\eta=0.1$, and
$Y_1=1$, and compares PTD-SCEQ, PTD-OSA, and G2EGM across 100 configurations
from fixed-seed Latin-hypercube sampling of $(\beta,\gamma,x_1)$
on $[0.90,0.995]\times[0.5,3.5]\times[3,50]$, with 100 hidden income
paths per configuration for the Monte Carlo integration of the
expected utility in \eqref{eq: policy welfare}.
Relative to the i.i.d.
contest, the upper bound of $\gamma$ is 3.5 to limit the cost of
G2EGM policy construction at high risk aversion and high patience.
The comparator G2EGM uses a post-decision grid with 1,601 log-spaced
asset points on $[0,30{,}000]$ and 61 log-income nodes, and a
$1{,}201\times41$ common grid on cash and log income. Both log-income
grids use centered sinh spacing on $[-3,3]$; the common cash grid uses
shifted log spacing on $[3,~33{,}020]$.
PTD-OSA and G2EGM share the same
five-node Gauss--Hermite rule for numerical integration over income shocks.
For timing, we simulate the same income path on a single thread for five
agents with $\gamma\in\{1,1.5,2,2.5,3\}$, fixing $\beta=0.98$ and
$x_1=16$.

\Cref{tab: ar1 contest outcomes} reports the winning shares and the
mean and median single-path times across these five agents.
G2EGM has the largest point-win share at 49 percent, followed by
PTD-SCEQ at 23 percent and PTD-OSA at 16 percent.
For a single-path simulation, G2EGM averages about 200 seconds,
roughly ten times the DC-EGM runtime in the baseline i.i.d.\ case,
while both PTD methods remain below one second on average.
This reflects PTD's avoidance of grids over the state space, although higher-dimensional
shocks can increase its numerical integration costs.

\begin{table}[H]
  \centering
  \caption{AR(1) contest outcomes and single-path elapsed time}
  \label{tab: ar1 contest outcomes}
\begin{tabular}{lrrrr}
\toprule
Method & \makecell{Point win\\(\%)} & \makecell{Resolved win\\(\%)} & \makecell{Mean time\\(s)} & \makecell{Median time\\(s)} \\
\midrule
PTD-SCEQ & 23 & 1 & 0.097 & 0.096 \\
PTD-OSA & 16 & 0 & 0.523 & 0.495 \\
G2EGM & 49 & 6 & 201.022 & 196.948 \\
\bottomrule
\end{tabular}

  \fnote{Notes: Times cover a fresh solve and one path on a single thread
    after warmup; means and medians are across the five preference settings.
    Point and resolved wins are defined as in
    \Cref{tab: i.i.d. contest outcomes}.}
\end{table}

\begin{figure}[htbp]
  \centering
  \includegraphics[width=\textwidth]{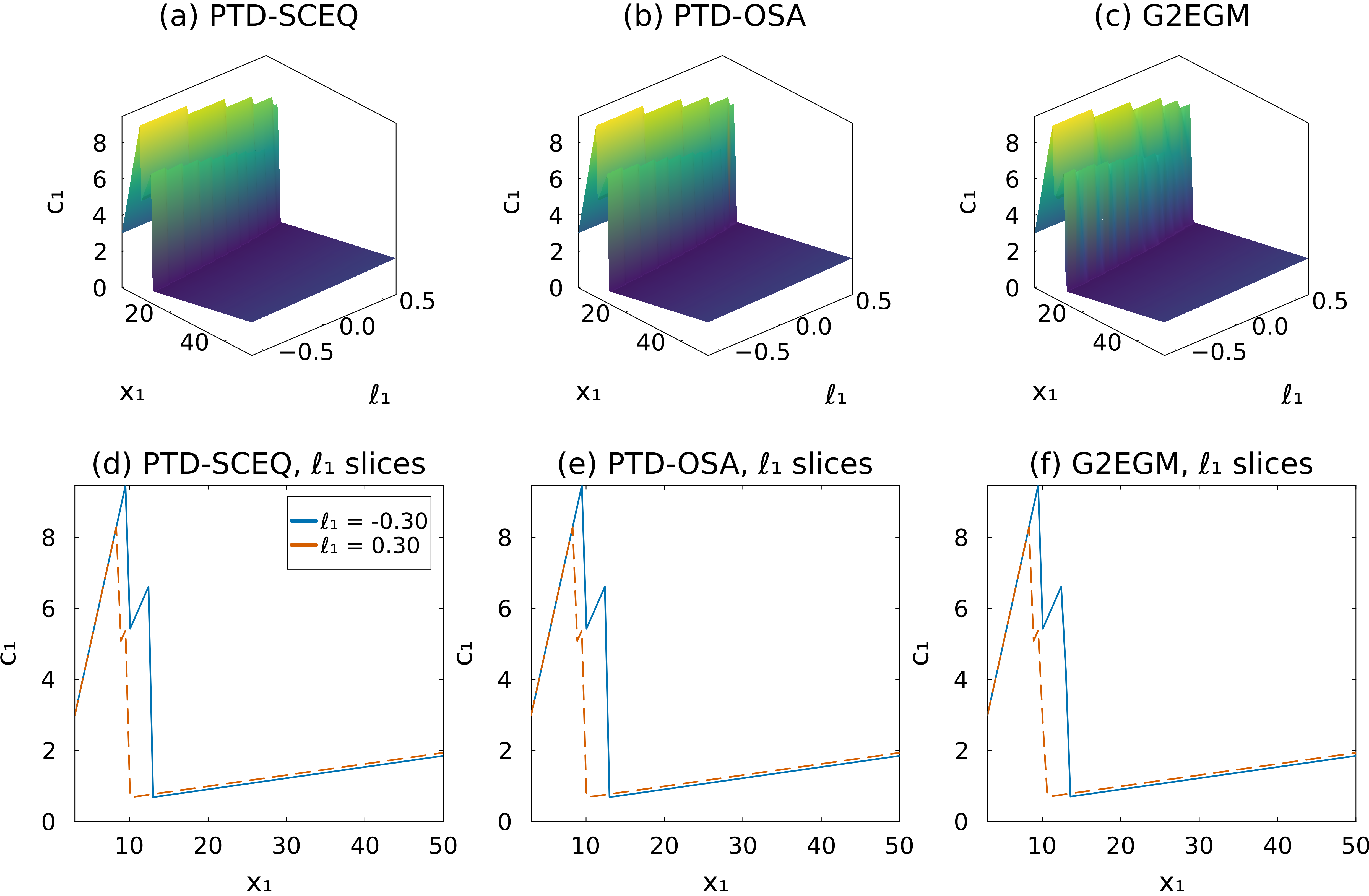}
  \caption{Date-1 consumption policies in the scalar AR(1) example}
  \label{fig: ar1 policy surface}
  \fnote{Notes: $x_1$ is date-1 cash on hand, $\ell_1$ is date-1 log
    income, and $c_1$ is date-1 consumption. The bottom row shows
    policy slices at $\ell_1\in\{-0.3,0.3\}$.}
\end{figure}

\Fref{fig: ar1 policy surface} plots the
date-1 consumption policies with log utility and $\beta=0.98$.
All three surfaces retain the discrete regime switches created by the
floor; the slices obtained by fixing date-1 income show the resulting
discontinuities.

\begin{figure}[htbp]
  \centering
  \includegraphics[width=0.90\textwidth]{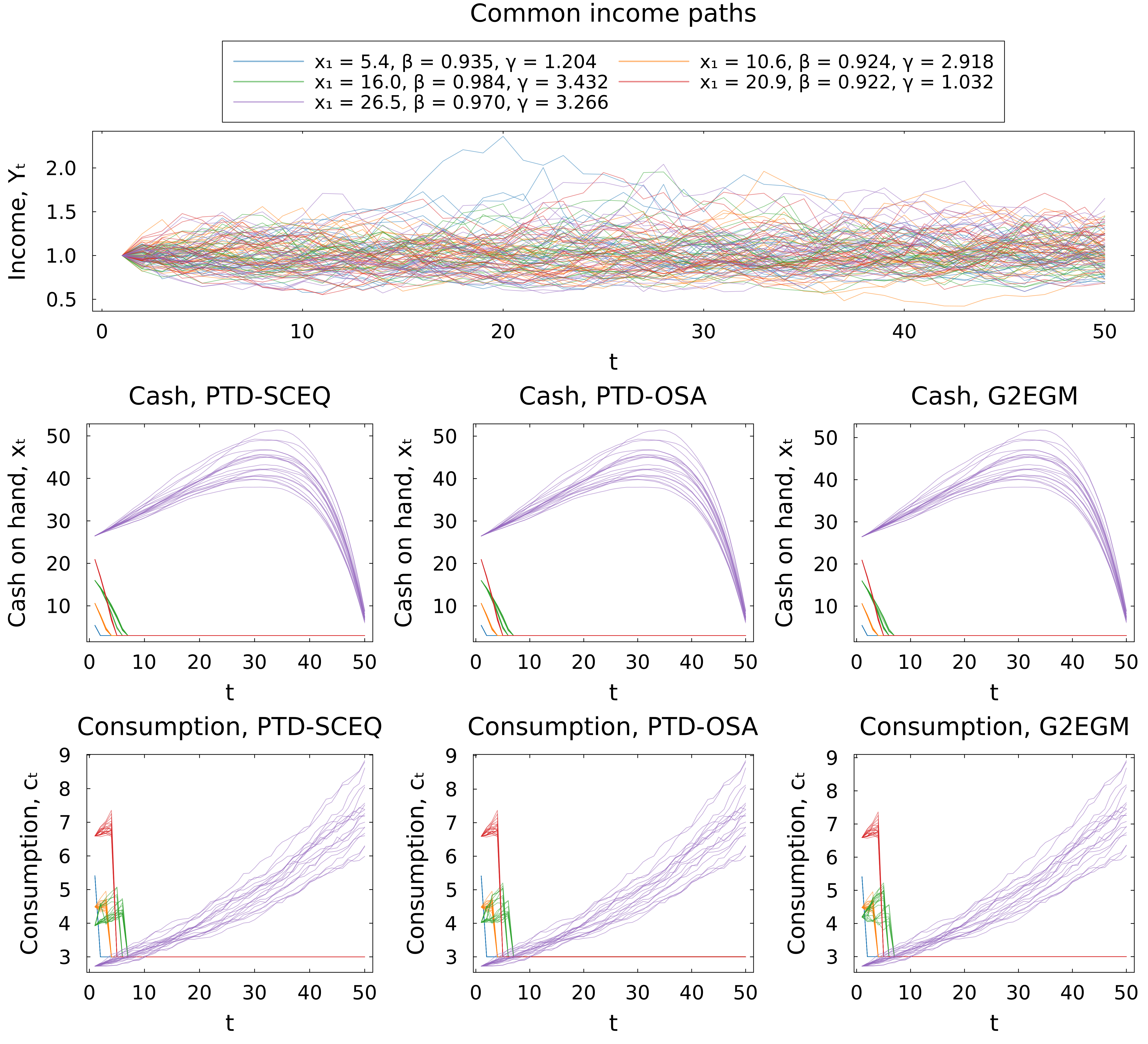}
  \caption{Paths for five AR(1) contest configurations}
  \label{fig: ar1 policy paths}
  \fnote{Notes: The five groups use the contest configurations closest
    to the stated initial cash points, with preferences varying across
    groups. Each group uses its first 20 original income paths, shared
    by all three methods.}
\end{figure}

\Fref{fig: ar1 policy paths} replays five heterogeneous contest
configurations near initial cash points $5.5$, $10.75$, $16$, $21.25$,
and $26.5$, with 20 income paths per configuration. It shows agents
who remain at the consumption floor as well as agents who continue to save.

\Cref{tab:ar1-ce-gaps} reports the pairwise consumption-equivalent gaps
and resolution shares.
G2EGM has resolved pairwise wins over PTD-SCEQ and PTD-OSA in 11 and
6 percent of configurations, respectively.
The 5th-percentile consumption-equivalent gaps of PTD-SCEQ and PTD-OSA
relative to G2EGM are approximately $-0.0076\%$ and $-0.0029\%$, respectively.
The smaller lower-tail shortfall under PTD-OSA is consistent with its
capturing part of the precautionary saving motive.

\begin{table}[H]
  \singlespacing
  \centering
  \caption{AR(1) pairwise consumption-equivalent gaps (CEGs) and resolution}
  \label{tab:ar1-ce-gaps}
  {\small\setlength{\tabcolsep}{4pt}
\begin{tabular}{llrrrrrr}
\toprule
 & & \multicolumn{3}{c}{CEG (basis points)} & \multicolumn{3}{c}{Pairwise resolution (\%)} \\
\cmidrule(lr){3-5}\cmidrule(lr){6-8}
Method A & Method B & P5 & Median & P95 & A resolved & B resolved & Unresolved \\
\midrule
\multicolumn{8}{l}{AR(1) ($\rho=0.9$, $\sigma=0.1$, $Y_1=1$)} \\
PTD-SCEQ & PTD-OSA & -0.650 & -0.001 & 0.010 & 1.00 & 14.00 & 85.00 \\
PTD-SCEQ & G2EGM & -0.761 & -0.000 & 0.263 & 1.00 & 11.00 & 88.00 \\
PTD-OSA & G2EGM & -0.287 & -0.000 & 0.175 & 2.00 & 6.00 & 92.00 \\
\bottomrule
\end{tabular}
\fnote{Notes: CEG is the consumption-equivalent gap; positive values favor method A. One basis point equals 0.01\%. A or B is resolved when its paired 95\% utility-difference interval favors that method.}
}
\end{table}

\FloatBarrier
\subsubsection{Example 3, HSZ}

For the HSZ example in \eqref{eq: hsz income processes}
with three continuous state variables,
solving the model by EGM is too time-consuming for a
heterogeneous agent utility contest.
Thus, we use log utility and $\beta=0.98$.
Log earnings and
log medical expenditure follow independent AR(1) processes with
persistence 0.9, innovation standard deviation 0.1,
and unconditional
log means $\mu_e=\log2$ and $\mu_m=\log1.5$;
net income is earnings minus
medical expenditure.
Initial earnings and medical expenditure
are $\exp(e_1)=2$ and $\exp(m_1)=1.5$,
giving initial net income $y_1=0.5$.
We use
five initial cash points, $\{5.5,10.75,16,21.25,26.5\}$.
For the utility comparison, we evaluate
the same 100 shock paths at every starting point.

G2EGM solves the model on three-dimensional tensor grids with 401
asset or cash nodes and 17 nodes in each income/expense dimension,
hence
$401\times17\times17=115{,}889$ nodes per age in both
the log-spaced end-of-period asset
grid spanning $[0,300]$,
and the log-spaced cash-on-hand grid spanning
$[3,379]$.
These marginals are much sparser than in the AR(1) case.
PTD-OSA and G2EGM share the same
$5\times5$ tensor quadrature rule for numerical integration over
earnings and medical-expenditure shocks.

\begin{figure}[htbp]
  \centering
  \includegraphics[width=0.90\textwidth]{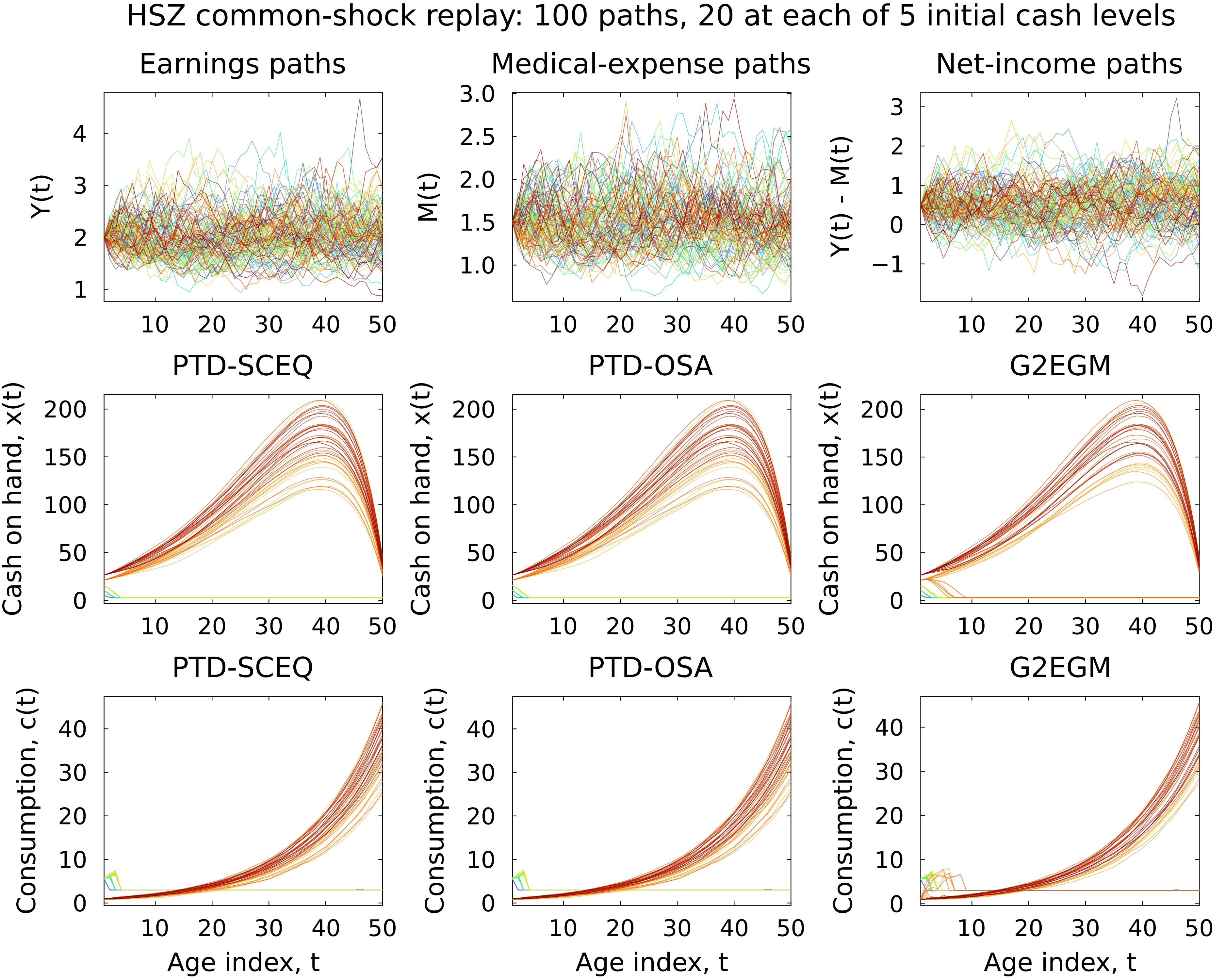}
  \caption{Paths in the HSZ example}
  \label{fig: hsz policy paths}
  \fnote{Notes: The top row shows the common earnings,
    medical-expenditure, and net-income paths. The middle and bottom rows
    show cash and consumption under PTD-SCEQ, PTD-OSA, and G2EGM.}
\end{figure}

At the baseline grid resolution, the methods sometimes choose different
saving paths in \Fref{fig: hsz policy paths}.

\Cref{tab: hsz utility comparison} reports the 5th percentile, median,
and 95th percentile of consumption-equivalent gaps across the 100 paired
paths at each starting cash level, with positive values favoring PTD
over G2EGM. At $x_1=21.25$,
G2EGM produces floor transfers on 26 of 100 paths, compared with none
under either PTD method. Both PTD methods have a median
consumption-equivalent gap relative to G2EGM of approximately $0.62\%$,
with a 95th percentile of approximately $15.15\%$.\footnote{
  With agent setting and shocks fixed,
  increasing each exogenous grid from 17 to 18 nodes raises initial
  G2EGM consumption at $x_1=21.25$ from 1.188 to 2.635 and the number
  of floor-transfer paths from 26 to 73; 19 nodes gives 17 such paths.
  The 17- and 19-node grids contain the initial earnings and medical
  states exactly, whereas the 18-node grid requires interpolation
  across them. This illustrates that increasing the number of grid points
  need not improve EGM results monotonically in higher-dimensional
  problems, even if the approximation converges to the true policy
  as the grid becomes arbitrarily fine.}
Because the G2EGM outcome at $x_1=21.25$ changes this much with small
changes in the exogenous grids, we read these gaps as evidence of the
sensitivity of grid-based policies near the floor in this example, rather
than as a precise measure of the welfare cost of using G2EGM.  PTD-SCEQ and
PTD-OSA, which use no exogenous grid, agree closely with each other at
every starting point.

\begin{table}[H]
  \centering
  \caption{HSZ consumption-equivalent gaps (CEGs) and floor transfers}
  \label{tab: hsz utility comparison}
  {\small\setlength{\tabcolsep}{4pt}
\begin{tabular}{rrrrrrrrrr}
\toprule
& \multicolumn{3}{c}{Floor-transfer paths} & \multicolumn{3}{c}{\makecell{PTD-SCEQ vs G2EGM\\CEG (\%)}} & \multicolumn{3}{c}{\makecell{PTD-OSA vs G2EGM\\CEG (\%)}} \\
\cmidrule(lr){2-4}\cmidrule(lr){5-7}\cmidrule(lr){8-10}
\makecell{Initial\\cash} & \makecell{PTD-\\SCEQ} & \makecell{PTD-\\OSA} & G2EGM & P5 & Median & P95 & P5 & Median & P95 \\
\midrule
5.50 & 100/100 & 100/100 & 100/100 & 0.000 & 0.000 & 0.000 & 0.000 & 0.000 & 0.000 \\
10.75 & 100/100 & 100/100 & 100/100 & -0.000 & 0.000 & 0.000 & -0.000 & 0.000 & 0.000 \\
16.00 & 100/100 & 100/100 & 100/100 & -0.001 & 0.000 & 0.062 & -0.001 & 0.000 & 0.062 \\
21.25 & 0/100 & 0/100 & 26/100 & -0.036 & 0.620 & 15.146 & -0.039 & 0.622 & 15.146 \\
26.50 & 0/100 & 0/100 & 0/100 & -0.012 & 0.001 & 0.040 & -0.010 & 0.001 & 0.041 \\
\bottomrule
\end{tabular}
}
  \fnote{Notes: Floor counts are paths receiving at least one transfer.
    CEGs scale each G2EGM consumption path to match PTD utility;
    positive values favor PTD. P5 and P95 are the 5th and 95th
    percentiles across paired paths.}
\end{table}

For timing, we simulate 100 paths at $x_1=16$ on a single thread,
reusing G2EGM's policy and PTD's cached plans across paths.
\Cref{tab: hsz example timings} reports construction time and the mean
and median of construction plus one-path simulation time.
G2EGM has a substantial construction cost but simulates subsequent paths
much faster, whereas both PTD methods optimize along each simulated path.
PTD-SCEQ uses a single certainty-equivalent path at each decision,
with a runtime comparable to the AR(1) case.
The longer runtime of PTD-OSA reflects the need to evaluate
25 quadrature continuations for each saving decision, compared with
five in the AR(1) case.

\begin{table}[H]
  \centering
  \caption{HSZ construction and single-path times}
  \label{tab: hsz example timings}
\begin{tabular}{lrrr}
\toprule
Method & \makecell{Construction\\(s)} & \makecell{Mean time\\(s)} & \makecell{Median time\\(s)} \\
\midrule
PTD-SCEQ & 0.000 & 0.067 & 0.063 \\
PTD-OSA & 0.000 & 2.092 & 2.051 \\
G2EGM & 636.526 & 636.526 & 636.526 \\
\bottomrule
\end{tabular}

  \fnote{Notes: Log utility, $\beta=0.98$, and $x_1=16$.
    Mean and median times add the fixed construction cost to simulation
    times across 100 paths sharing the same policy or cached plans.
    PTD is a simulation-based solver with no separate policy-construction phase.
    All times are in seconds and exclude warmup.}
\end{table}

  \FloatBarrier

  \section{Conclusion}
  \label{sec: conclusion}
  
In this paper we develop the policy-tree descendant (PTD) algorithm
for a class of discrete-time dynamic models with piecewise-affine optimal
policies and use the consumption--saving model with a safety net
as an illustration.
This class combines HARA preferences with piecewise-affine
transitions and a nonnegative-saving constraint, as specified in \Cref{asmp: pa class}.
The consumption floor makes the problem non-convex: the value
function acquires kinks, the consumption policy becomes discontinuous, and
these features multiply over backward induction.  PTD embraces this
structure instead of smoothing it over: it represents the policy function
as a tree of affine segments, each produced from its parent in closed form
through the inverse Euler equation and refined by locating the single
crossing of the competing value segments to a prescribed numerical
tolerance.

The deterministic solver is entirely grid-free, and it serves in
turn as the engine of two simulation-based stochastic solvers: PTD-SCEQ,
which follows the simulated certainty-equivalent approximation of
\citet{cai2023sceq}, and PTD-OSA, which implements the one-step rollout
idea of \citet{bertsekas2025course}.
In the utility contest of \Cref{sec: deterministic solver}, PTD
matches the highest lifetime utility within numerical tolerance in
9,999 of 10,000 randomized configurations at a speed comparable to the
coarsest DC-EGM configuration.
In the model with i.i.d.\ income risk, both PTD variants record more
resolved pairwise welfare wins than losses against DC-EGM.
Most AR(1) contests remain unresolved at the available Monte Carlo precision.
In the three-state HSZ example based on \citet{hubbard1995precautionary},
PTD also yields welfare gains over G2EGM at some initial wealth levels
on the tested grid.
PTD-SCEQ is the fastest method in the reported stochastic single-path
comparisons. In the HSZ example, PTD-SCEQ and PTD-OSA are approximately
9,500 and 300 times faster than G2EGM, respectively, for single-path
simulation.

One computational tradeoff between PTD and EGM
concerns the cost of locating the switching points at which
the agent moves between competing local optima.
EGM declines to solve any equation---it compares candidate values on a fixed grid, so the
switching points are resolved only up to the grid resolution, paths that
leave the grid domain are extrapolated, the grid must be tuned to each
calibration, and its size grows exponentially with the number of
persistent shocks.
PTD declines to lay down a grid---it represents the deterministic policy
through affine segments and locates switching points using one-dimensional
root finding.
Its stochastic variants build certainty-equivalent
plans as needed during simulation.
By avoiding policy grids over exogenous states,
PTD can achieve larger speed advantages as the number
of exogenous state variables increases, particularly when using PTD-SCEQ.

The practical implication is that relative computational
costs depend on the number of paths simulated per distinct DP
problem and the number of exogenous state variables.
When many paths share a problem, EGM can reuse its policy and
amortize its construction cost. PTD can also reuse cached
certainty-equivalent plans only when planning inputs coincide.
The potential benefit of PTD is therefore strongest when heterogeneity
requires many distinct solutions and few paths use each solution.
For example, PTD could facilitate estimation of extensions of the structural
models of \citet{hubbard1995precautionary} and \citet{de2010elderly}
in which agents' preferences are drawn from a parametric distribution
or agents have different income processes,
whereas repeated policy construction for distinct preference and
income-process specifications can pose a formidable computational
challenge for EGM.

The limitations of PTD map out the directions for future research.  The
descendant step is available in closed form only within the
piecewise-affine class, and the policy tree is a one-dimensional object,
so the method as it stands accommodates a single endogenous state.  A
natural first extension is the retirement model of
\citet{iskhakov2017endogenous}, which satisfies the monotone-saving
condition on which the refinement step rests; the policy tree would then
carry one family of segments per discrete alternative.  A second is to
equip the stochastic solvers, whose accuracy we have established only by
simulation, with error bounds or a deeper rollout.  The most ambitious
extension is to multiple endogenous states, which the endogenous grid
framework accommodates \citep{druedahl2017general}: the one-dimensional
policy segments would become simplex-based policy cells, and the open
challenge is a geometric analog of the monotone-saving ordering that
controls their proliferation.  We leave these extensions to future work.

\end{spacing}

\newpage
\begin{spacing}{1.5} 
  \begin{spacing}{1} 
    \appendix
    \crefalias{section}{appendix}
    \hypersetup{bookmarksnumbered=true}
    \makeatletter
    \renewcommand*{\Hy@numberline}[1]{\appendixname\space#1: }
    \renewcommand{\@seccntformat}[1]{%
      \ifstrequal{#1}{section}{\appendixname~}{}%
      \csname the#1\endcsname\quad}
    \makeatother
    \section{Mathematical Proofs}
    \label{Appendix: proofs}
    \label{sec: proofs}
    \setcounter{equation}{0}
\renewcommand{\theequation}{{A.\arabic{equation}}}
\renewcommand{\theHequation}{A.\arabic{equation}}

\begin{proof}[Proof of \Cref{thm: affine cps}]
    \phantomsection
    \label{proof: affine cps}
    Let the active branch be $x'=R_i\big[x-c^{k+1}_{t-1}(x)\big]+y_i$ with
    $R_i>0$, where $x'$ denotes the next-period state.  By the definition of
    $\psi_{\beta R_i}$, the Euler equation in \Cref{def: child policy} is
    equivalent to the inverse Euler equation
    \begin{equation}
        \label{eq: inverse Euler}
        c^{k+1}_{t-1}(x)=\psi_{\beta R_i}\big(c^k_t(x')\big)
        =p+q\,c^k_t(x').
    \end{equation}
    Substituting the affine parent into \eqref{eq: inverse Euler} gives
    \begin{equation*}
        \big(1+q b_1R_i\big)\,c^{k+1}_{t-1}(x)
        =p+q(b_0+b_1y_i)+q b_1R_ix .
    \end{equation*}
    Because $q,R_i>0$ and $b_1\geqslant0$, the coefficient $1+q b_1R_i$ is
    strictly positive, which yields \eqref{eq: general child coefficients}
    with $d_1\in[0,1)$.  All domain restrictions are affine inequalities, so
    their intersection is an interval.
\end{proof}

\begin{proof}[Proof of \Cref{thm: policy child}]
    \phantomsection
    \label{proof: policy child}
    The proof uses \Cref{lemma: envelope} at the parent date $t$, which holds
    at $t=T$ by \Cref{asmp: pa class}(iv) and is established for $t<T$ in
    the proof of \Cref{thm: ptd exact} before the present theorem is applied.
    Fix $x>0$ and an optimal action $c>0$, and let $a=x-c$.
    If the action lies on a corner candidate, the claim holds.
    Otherwise, $a>0$ lies in the interior of a positive-slope branch cell,
    since reducing saving on a flat branch would strictly improve the payoff.
    Write $z=R_i a+y_i$ and $H(a')=u(x-a')+\beta v_t(R_i a'+y_i)$ for $a'$
    near $a$.  By \Cref{lemma: envelope},
    \begin{equation}
        \label{eq: two period perturbation}
        H'_\pm(a)=-u'(c)+\beta R_i u'\big(c_t^\star(z\pm)\big),
    \end{equation}
    and since $c_t^\star$ never jumps up, $H'_-(a)\leq H'_+(a)$.  Local
    optimality requires $H'_-(a)\geq0\geq H'_+(a)$, so $H'_-(a)=H'_+(a)=0$:
    the parent policy is continuous at $z$ and
    $u'(c)=\beta R_i u'(c_t^\star(z))$.  Let $c^{\star k}_t$ be the
    refinement whose domain contains $[z-\epsilon,z]$ for some $\epsilon>0$.
    The action satisfies the Euler equation of \Cref{def: child policy} with
    this parent.  For $z'\in(z-\epsilon,z)$ close to $z$, the inverse state
    map $\chi$ of this parent, which is continuous and strictly increasing,
    yields child actions that satisfy $0<c<x$ and $a\in\operatorname{int}A_i$
    by continuity.  Hence the child is nondegenerate, $x=\chi(z)$ lies in the
    closure of its domain, and the child prescribes $c$ at $x$.

    In the illustration model the only kink of $f_{t-1}$ is the right end
    $\bar a=(\underline x-y_t)/R$ of the flat safety-net branch, where
    $f_{t-1}(\bar a)=f_{t-1}(0)$, so holding saving at $\bar a$ is strictly
    dominated by consuming all wealth.
\end{proof}

\begin{proof}[Proof of \Cref{thm: nondecreasing a}]
    \label{proof: nondecreasing a}
    For $t<T$ write the objective as
    \[
        H_x(a)=u(x-a)+W_t(a),\qquad
        W_t(a)=\beta v_{t+1}(f_t(a)),\qquad
        a\in[0,x).
    \]
    Take $x_2>x_1$ and optimal choices
    $a_2,a_1$, and suppose $a_2<a_1$.  Both choices are feasible at both
    states.  Indeed,
    \[
        0\leq a_2<a_1<x_1<x_2.
    \]
    The two cross-consumption choices lie between the original optimal
    consumptions $x_1-a_1$ and $x_2-a_2$, and thus also belong to the
    open utility domain.  Revealed preference implies
    \begin{align*}
        W_t(a_1)-W_t(a_2) & \geq u(x_1-a_2)-u(x_1-a_1), \\
        W_t(a_1)-W_t(a_2) & \leq u(x_2-a_2)-u(x_2-a_1).
    \end{align*}
    With $d=a_1-a_2>0$, strict concavity says that
    $u(z+d)-u(z)$ is strictly decreasing in $z$.  Since
    $x_2-a_1>x_1-a_1$, the first right-hand side is strictly greater than
    the second, a contradiction.
\end{proof}

\begin{proof}[Proof of \Cref{lemma: saving bands}]
    \phantomsection
    \label{proof: saving bands}
    The saving of the consume-all segment is $0$ and that of a corner
    candidate is $\bar a$.  On the interior of a child's domain,
    \Cref{def: child policy} requires $a\in\operatorname{int}A_i$ and
    $R_ia+y_i\in\operatorname{int}\dom(c^{\star k}_t)$, so the saving lies in
    $S_{k,i}$, an open interval.  Bands of children along different branches
    lie in disjoint open cells.  Along the same branch, $a\mapsto R_ia+y_i$
    is injective and the interiors of distinct parent domains are disjoint,
    so the bands are disjoint.  The points $0$ and $\bar a$ are endpoints of
    branch cells, so they belong to no band $S_{k,i}\subseteq\operatorname{int}A_i$,
    and distinct corner candidates have distinct points.
\end{proof}

\begin{proof}[Proof of \Cref{lemma: single crossing}]
    \phantomsection
    \label{proof: single crossing}
    For a corner candidate saving is fixed, so the continuation term in
    \eqref{eq: value segment} is constant and $v_p'=u'\circ p$.  For the
    child of $c^{\star k}_t$ along branch $i$ with slope $d_1$, next-period
    wealth $z$ lies in $\operatorname{int}\dom(c^{\star k}_t)$, where
    $v_t'(z)=u'(c^{\star k}_t(z))$ by \Cref{lemma: envelope}.
    Differentiating \eqref{eq: value segment} and using the Euler equation
    in \Cref{def: child policy} gives
    \[
        v_p'(x)=d_1u'\big(p(x)\big)
        +(1-d_1)\beta R_i u'\big(c^{\star k}_t(z)\big)=u'\big(p(x)\big).
    \]
    Hence $\Delta'(x)=u'(p(x))-u'(q(x))<0$, because $p(x)>q(x)$ by
    \Cref{lemma: saving bands} and $u'$ is strictly decreasing.
\end{proof}

\begin{proof}[Proof of \Cref{thm: ptd exact} and of \Cref{lemma: envelope} for $t<T$]
    \phantomsection
    \label{proof: ptd exact}
    For each $t$, let $P_t$ be the statement that $c_t^\star$ is represented
    by a policy collection $\mathbf c_t$ whose refinements are affine with
    nonnegative slopes, and that the conclusions of \Cref{lemma: envelope}
    hold at $t$.  By \Cref{asmp: pa class}(iv), $P_T$ holds once adjacent
    terminal pieces with identical coefficients are merged.  We show that
    $P_t$ implies $P_{t-1}$ for $t\in\{2,\dots,T\}$ and that
    \Cref{alg: deterministic ptd} computes $\mathbf c_{t-1}$ from
    $\mathbf c_t$.  \Cref{thm: policy child} and
    \Cref{lemma: single crossing} at $t-1$ use only $P_t$, so their proofs
    are part of this induction.

    \emph{Candidates.}  By \Cref{thm: affine cps}, each parent refinement
    generates along each positive-slope branch at most one child, which is
    affine with slope in $[0,1)$ and closed-form coefficients; corner
    candidates are affine with slope one.  There are finitely many
    candidates and every candidate action is feasible.  By
    \Cref{thm: policy child}, at every $x>0$ some candidate whose domain
    contains $x$ prescribes an optimal action.  Hence $v_{t-1}(x)$ is the
    maximum of the value segments defined at $x$, and $c^\star_{t-1}(x)$ is
    the action of a maximizing candidate, the one that saves most in case
    of a tie.

    \emph{Fusion.}  Fix a cell $[e_k,e_{k+1}]$ of \Cref{alg: F}; each
    candidate is defined either on the whole cell or on none of its
    interior.  We claim that after each candidate is processed, $E$ lists
    restrictions of processed candidates in increasing saving order, with
    abutting domains that cover the cell, and represents their upper
    envelope under the save-more tie rule.  Suppose the claim holds before
    $q=q_j$ is processed.  By \Cref{lemma: single crossing}, for each
    processed candidate $p$ the set of points of the cell where
    $v_q\geq v_p$ is empty or a closed interval that contains the right end
    of the cell.  Hence the set where $q$ weakly beats all processed
    candidates is a right-hand interval $[\xi,e_{k+1}]$ of the cell,
    possibly empty.  Scanning the envelope from the right,
    \Cref{alg: F} removes every piece on which $q$ weakly beats it, and
    either stops at a piece on which $q$ is worse except possibly at its
    right end, so that $\xi$ is that end, or locates $\xi$ inside the
    piece where the two cross.  Appending $q$ on $[\xi,e_{k+1}]$ restores
    the claim.  Concatenating the cells therefore yields $c^\star_{t-1}$.
    Merging adjacent segments with identical coefficients makes every
    refinement maximal, so $\mathbf c_{t-1}$ satisfies
    \Cref{def: policy collection} and is unique.

    \emph{Properties at $t-1$.}  The refinements are affine with nonnegative
    slopes.  By \Cref{asmp: pa class}(ii)--(iii) and continuity of $v_t$,
    Berge's maximum theorem applies locally with consumption restricted to a
    compact subset of $\R_{++}$, so $v_{t-1}$ is continuous.  On the interior
    of each refinement, $v_{t-1}$ coincides with the value segment of a
    candidate, so $v_{t-1}'=u'(c^\star_{t-1})$ there by
    \Cref{lemma: single crossing}.  Since $v_{t-1}$ is continuous and
    $c^\star_{t-1}$ has finitely many affine pieces, the one-sided derivatives
    at the joins are the limits $u'(c^\star_{t-1}(x\pm))$.  Finally,
    $t-1\leq T-1$, so the selected saving is nondecreasing by
    \Cref{thm: nondecreasing a}, and
    $c_{t-1}^\star(x+)-c_{t-1}^\star(x-)
    =-\big(a_{t-1}^\star(x+)-a_{t-1}^\star(x-)\big)\leq0$.  This proves
    $P_{t-1}$.

    \emph{Operations.}  At every date, \eqref{eq: policy collection bound}
    bounds the number of candidates, hence of cells and root-finding
    problems, and Brent's method reaches any positive tolerance in finitely
    many steps.  Since the horizon is finite, the total number of operations
    is finite.
\end{proof}

\begin{proof}[Proof of \Cref{lemma: inada}]
    \phantomsection
    \label{proof: inada}
    We show by backward induction that (iii) holds at every date.  The
    induction in the proof of \Cref{thm: ptd exact} derives $P_{t-1}$ from
    $P_t$ and (iii) at $t-1$, so it suffices to derive (iii) at $t-1$ from
    $P_t$ and (iii) at $t$.

    At $T$, $c_T^\star$ is positive, has finitely many affine pieces with
    nonnegative slopes, never jumps up and is right-continuous under the
    save-more rule.  On a compact interval $[a,b]\subset\R_{++}$ it is
    therefore bounded below by the minimum of its values at $a$ and at the
    finitely many joins in $(a,b]$, which is positive, and above by $b$.

    Suppose $P_t$ and (iii) at $t$ hold, and fix $[a,b]\subset\R_{++}$.
    Since $f_{t-1}$ is nondecreasing with $f_{t-1}(0)>0$, it maps $[0,b]$
    into a compact interval $I\subset\R_{++}$, on which $c_t^\star\geq\delta$
    for some $\delta>0$ by (iii) at $t$.  By \Cref{lemma: envelope},
    $v_t$ is continuous with one-sided derivatives bounded by $u'(\delta)$
    on $I$, so it is Lipschitz there, and
    $W(s):=\beta v_t(f_{t-1}(s))$ is Lipschitz on $[0,b]$ with constant
    $L:=\beta\bar R u'(\delta)$, where $\bar R$ is the largest slope of
    $f_{t-1}$.  Because $u'(0+)=+\infty$, there is $\epsilon\in(0,a]$ with
    $u'>L$ on $(0,\epsilon)$.  For $x\in[a,b]$ and $0<c<c'\leq\epsilon$,
    \[
        \big[u(c')+W(x-c')\big]-\big[u(c)+W(x-c)\big]
        \geq\int_c^{c'}u'(s)\,ds-L(c'-c)>0,
    \]
    so the objective is strictly increasing on $(0,\epsilon]$.  It is
    continuous on the compact interval $[\epsilon,x]$ and therefore attains
    its maximum there, and every maximizer lies in $[\epsilon,b]$.  This is
    (iii) at $t-1$.
\end{proof}

\begin{proof}[Proof of \Cref{prop: osa euler}]
    \label{proof: osa euler}
    Fix $(t,x_t,s_t)$ and let $c_t^*\in(0,x_t)$ be any OSA maximizer.  To
    simplify notation, define
    \[
        z_{t+1}^j(c_t):=R(x_t-c_t)+y_{t+1}^j,
        \qquad
        x_{t+1}^j(c_t):=\max\{z_{t+1}^j(c_t),\underline{x}\},
    \]
    \[
        V_j(\hat{x}_{t+1}):=
        v^{\mathrm{CE}}_{t+1\mid t+1}(\hat{x}_{t+1};s_{t+1}^j),
        \qquad
        F_j(c_t):=V_j\big(x_{t+1}^j(c_t)\big).
    \]
    Thus
    \begin{equation}
        \widehat Q_t^{\mathrm{OSA}}(c_t;x_t,s_t)
        =u(c_t)+\beta\sum_{j=1}^{J}w_jF_j(c_t).
        \label{eq: appendix osa objective}
    \end{equation}
    Gauss--Hermite weights are strictly positive.

    Define
    \[
        \mathcal J_+:=\{j:z_{t+1}^j(c_t^*)>\underline{x}\},
    \]
    and write $x_{t+1}^{j,*}:=x_{t+1}^j(c_t^*)$.  For every
    $j\in\mathcal J_+$, select a CE-optimal plan from $x_{t+1}^{j,*}$ and
    denote its first consumption and assets by
    \[
        \bar c_{t+1}^j
        :=c^{\mathrm{CE}}_{t+1\mid t+1}
        (x_{t+1}^{j,*};s_{t+1}^j)>0,
        \qquad
        \bar a_{t+1}^j:=x_{t+1}^{j,*}-\bar c_{t+1}^j.
    \]
    If next-period cash changes locally from $x_{t+1}^{j,*}$ to
    $\hat{x}_{t+1}$, hold $\bar a_{t+1}^j$ and all later choices fixed and
    change next-period consumption to
    $\bar c_{t+1}^j+\hat{x}_{t+1}-x_{t+1}^{j,*}$.  This feasible deviation
    gives the differentiable lower support
    \begin{equation}
        \ell_j(\hat{x}_{t+1})
        :=u(\bar c_{t+1}^j+\hat{x}_{t+1}-x_{t+1}^{j,*})
        +V_j(x_{t+1}^{j,*})-u(\bar c_{t+1}^j)
        \leqslant V_j(\hat{x}_{t+1}).
        \label{eq: appendix osa lower support}
    \end{equation}
    Here $V_j(x_{t+1}^{j,*})-u(\bar c_{t+1}^j)$ is the discounted value of
    the selected plan after date $t+1$.  The inequality holds because the
    left-hand side is the value of this particular feasible plan from
    $\hat{x}_{t+1}$, whereas
    $V_j(\hat{x}_{t+1})$ is the maximum over all feasible CE plans.
    This is the lazy-policy
    construction used by \citet[]{clausen2020reverse}.

    For $j\in\mathcal J_+$, let
    $f_j(c_t):=\ell_j(z_{t+1}^j(c_t))$; this is a differentiable lower
    support of $F_j$ at $c_t^*$ with
    $f_j'(c_t^*)=-Ru'(\bar c_{t+1}^j)$, since the chosen plan fixes
    $\bar c_{t+1}^j$ and $x_{t+1}^{j,*}$.
    For $j\notin\mathcal J_+$, set
    \[
        f_j(c_t):=V_j(\underline{x}).
    \]
    This constant is a lower support of $F_j$ by monotonicity of $V_j$,
    since $x_{t+1}^j(c_t)\geqslant\underline{x}$ for every $c_t$, with
    equality at $c_t^*$.

    Therefore
    \[
        L(c_t):=u(c_t)+\beta\sum_{j=1}^{J}w_jf_j(c_t)
    \]
    is a differentiable lower support of
    $\widehat Q_t^{\mathrm{OSA}}(c_t;x_t,s_t)$ at $c_t^*$.  Since $c_t^*$ is an
    interior maximizer, the constant
    $U(c_t):=\widehat Q_t^{\mathrm{OSA}}(c_t^*;x_t,s_t)$ is a differentiable
    local upper support.  The Differentiable Sandwich Lemma
    \citep[Lemma~1]{clausen2020reverse} implies that the action value is
    differentiable at $c_t^*$ and
    \begin{equation}
        0=L'(c_t^*)
        =u'(c_t^*)
        -\beta R\sum_{j\in\mathcal J_+}w_j u'(\bar c_{t+1}^j).
        \label{eq: appendix osa foc}
    \end{equation}
    Since $\mathcal J_+$
    is exactly the set selected by the strict indicator
    in \eqref{eq: osa euler},
    this proves that equation for every interior maximizer.

    Now fix an interval of $c$ on which the set $\mathcal J_+$ and,
    for each $j\in\mathcal J_+$, the affine CE-policy segment
    $c^{\mathrm{CE}}_{t+1\mid t+1}(x';s_{t+1}^j)=b_0^j+b_1^jx'$ with
    $b_1^j\geqslant0$ (\Cref{thm: affine cps}) are fixed.  On it,
    \eqref{eq: osa euler} reads $r(c)=0$ with
    \[
        r(c):=u'(c)-\beta R\sum_{j\in\mathcal J_+}w_j\,
        u'\Big(b_0^j+b_1^j\big(R(x_t-c)+y_{t+1}^j\big)\Big).
    \]
    The first term is strictly decreasing in $c$, and each argument in the
    sum is nonincreasing in $c$, so the sum is nondecreasing; hence $r$ is
    strictly decreasing and has at most one root.  Finally, $c=0$ is not a
    maximizer: each $V_j$ is continuous with one-sided derivatives bounded
    on compact sets by \Cref{lemma: envelope,lemma: inada}, while
    $u'(0+)=+\infty$, so the objective increases near $c=0$.  Every
    maximizer is therefore $c=x_t$, an endpoint of such an interval, or an
    interior point of one, where it satisfies \eqref{eq: osa euler} and is
    its unique root.
\end{proof}

    \clearpage
    \section{Fusion with multiple transition branches}
\label{app: multibranch example}

Consider three dates, $u(c)=1-1/c$, $\beta=0.95$, and
$c_3(x)=x$. The subscript of $f_t$ denotes the date: saving
$a_t=x_t-c_t$ leads to next-period cash on hand $x_{t+1}=f_t(a_t)$,
for $t=1,2$, with transitions
\[
    f_2(a)=\begin{cases}
        2+0.5a,     & 0\le a\le1, \\
        2.5+2(a-1), & a\ge1,
    \end{cases}
    \qquad
    f_1(a)=\begin{cases}
        1+0.5a,        & 0\le a\le1.5, \\
        1.75+2(a-1.5), & 1.5\le a\le4, \\
        6.75+1.5(a-4), & a\ge4.
    \end{cases}
\]
Both transitions are continuous and increasing, with nonmonotone marginal
returns in $f_1$. This example illustrates how \Cref{alg: F} fuses
descendants from multiple positive-slope transition branches and corner
candidates.

\begin{figure}[htbp]
    \centering
    \includegraphics[width=\textwidth]{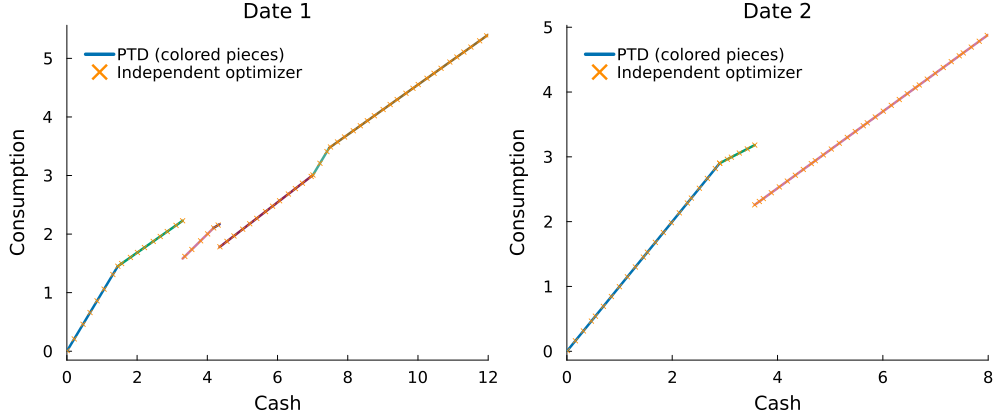}
    \caption{Consumption policies near their switching points.
        Different colors distinguish adjacent PTD policy pieces; orange crosses show
        independent direct optimization.}
    \label{fig: multibranch verification}
\end{figure}

We solve the model for $x_1\in[0.01,40]$, with continuation domains that
contain all reachable wealth levels.
We use a direct optimizer based on Brent's method from the Julia optimization
library \texttt{Optim.jl} to verify the accuracy of \Cref{alg: F}.
\Cref{tab: multibranch verification} reports the resulting
errors; \Cref{fig: multibranch verification} compares the
policies.

\begin{table}[htbp]
    \centering
    \caption{Verification of the multiple-branch example}
    \label{tab: multibranch verification}
    \begin{tabular}{rrrrr}
\toprule
Date & States & Pieces & Max. $|v-v^{\mathrm{ref}}|$ & Max. $|c-c^{\mathrm{ref}}|$ \\
\midrule
1 & 820 & 7 & $1.78\times10^{-15}$ & $5.38\times10^{-8}$ \\
2 & 807 & 3 & $1.42\times10^{-14}$ & $7.11\times10^{-15}$ \\
\bottomrule
\end{tabular}

\end{table}

  \end{spacing}

  \clearpage
  \section*{Declaration of generative AI and AI-assisted technologies
      in the writing process}
    During the preparation of this work the authors used Claude (Anthropic)
    and Codex (OpenAI) in order to improve the language and 
    readability of the manuscript, to assist with code development and proof checking.
    Afterwards the authors reviewed and edited the content as
    needed and take full responsibility for the content of the publication.
  
  \phantomsection
  \addcontentsline{toc}{section}{References}
  \bibliography{reference}
\end{spacing}

\end{document}